\documentclass[a4paper,twocolumn,10pt]{quantumarticle}
\pdfoutput=1
\usepackage[utf8]{inputenc}
\usepackage[T1]{fontenc}
\AtBeginDocument{\normalfont}
\input{glyphtounicode}\pdfgentounicode=1
\usepackage{amsmath,amssymb,amsthm,mathtools,bm}
\usepackage{graphicx}
\usepackage[numbers,sort&compress]{natbib}
\usepackage{hyperref}
\usepackage{booktabs}

\newtheorem{theorem}{Theorem}
\newtheorem{lemma}{Lemma}
\newtheorem{proposition}{Proposition}

\theoremstyle{definition}
\newtheorem{definition}{Definition}
\newtheorem{example}{Example}

\newcommand{\ket}[1]{|#1\rangle}
\newcommand{\bra}[1]{\langle #1|}
\newcommand{\proj}[1]{|#1\rangle\langle #1|}
\newcommand{\tr}{\mathrm{Tr}}
\newcommand{\EB}{\mathrm{EB}}
\newcommand{\SEP}{\mathrm{SEP}}
\newcommand{\Ebar}{\bar E}
\DeclareMathAlphabet{\mathbbone}{U}{fplmbb}{m}{n}
\newcommand{\one}{\mathbbone{1}}

\begin{document}

\title{Certifying Quantum Storage in a Target Mode under Imperfect Locality}

\author{Shirwan Abdullah}
\email{shirwan.abdullah@kissr.edu.krd}
\affiliation{Kurdistan Institution for Strategic Studies and Scientific Research, Sulaymaniyah 46001, Kurdistan Region, Iraq}

\maketitle

\begin{abstract}
A multimode memory can return a qubit perfectly even when its target mode holds only the classical key needed to read the qubit from another mode. Erasing the key can then destroy retrieved entanglement, so disturbing the target shows only that it was necessary. We show how to test the target's quantum role at a specified time, without modelling its internal dynamics, when other paths also reach the readout. Let $w$ bound the combined power transmissivity of such paths in a passive readout. For a fixed single-rail qubit readout scored on every trial, a Bell fidelity above $(1+w)/2$ certifies a quantum contribution from the target, and a classical target can attain equality. For a phase-insensitive Gaussian attenuator of transmissivity $\eta$ and added output noise $n_{\rm add}$, heterodyne measurements with a two-mode squeezed probe certify this role exactly when $\eta-n_{\rm add}>w$; otherwise a device with a classical target can reproduce the entire channel. Both tests allow any occupation of the competing modes if, on each classical branch, the state a classical target supplies to the readout is separable from those modes and the reference taken together. An independent target-to-output transfer measurement bounds $w$. In bulk acoustic resonators, hold-time spectroscopy bounds transfer from a declared frequency band, so $w$ covers all competing paths outside it. A calibrated reset of the competing paths gives a lower bound on the fidelity recoverable from the target alone. As an example we model a published bulk acoustic resonator, assuming exponential dephasing, zero error within the calibrated sector and at most $2\%$ of the population outside it. With a simulated calibration of a $\pm0.5$~MHz band, the predicted Bell fidelity stays above the certification threshold for holds up to $61.5~\mu$s for incoherent leakage and $22.8~\mu$s when leakage may be coherent.
\end{abstract}

\section{Introduction}

Mechanical resonators can now store quantum states. Microwave fields have been written into the motion of a drum and read out again~\cite{Palomaki2013Nature}. Entanglement between a microwave pulse and mechanical motion has been stored and recovered~\cite{Palomaki2013Science}, and propagating qubits have been converted into motion with a fidelity above the classical bound~\cite{Reed2017}. Bulk acoustic resonators coupled to superconducting qubits host many long-lived phonon modes that can be addressed one at a time~\cite{Chu2018,vonLupke2024,GarciaBelles2026}.

How to certify such storage is also well understood. If a reference stays entangled with the recovered state, the device cannot have acted as an entanglement-breaking channel, so it held quantum information. Timed quantum-input games verify a memory even with untrusted measurement devices~\cite{Rosset2018,Abiuso2023,Larsen2026}, and coherent-state fidelity benchmarks play the same role for continuous variables~\cite{Hammerer2005,NamikiKoashiImoto2008}. Self-testing certifies a memory with no device characterised~\cite{Sekatski2023}, and the average channel fidelity gives a common figure of merit~\cite{Barizien2026}. Here we trust the Bell or heterodyne measurement. The same logic has been proposed for gravity, where a non-entanglement-breaking optical channel between two gravitationally coupled optomechanical systems would rule out a classical, local mediator~\cite{Mari2026}.

These tests certify the device as a whole. In a device with many modes a more specific question arises: \emph{which} mode carried the state? Crosstalk in multimode memories is measured today as a loss of fidelity or as extra dephasing~\cite{You2024Crosstalk,CascadedRAQM2025}, which describes ordinary errors. Closer to our question, process witnesses can detect whether an environment supplies quantum memory across a sequence of interactions~\cite{GiarmatziCosta2021}, and two-time experiments on a trapped-ion processor have certified a qubit memory without trusting the devices, estimating the direct causal influence of crosstalk from an earlier setting on a later outcome and charging it to the classical bound~\cite{SantosEtAl2026Memory}. None of these tests rules out a device that, by design or by accident, keeps the state somewhere other than the declared mode. Sibling questions have been asked for other resources: which agent used the entanglement in a teleportation~\cite{Sanders2026}, what can be recovered from a target site and from a window of its neighbours in a simulated spin chain, also after a reset of the target~\cite{AnCaoCui2026}, and whether the memory of an environment must be quantum, judged from the system alone~\cite{BackerBeyerStrunz2024}. In the first, each alternative makes the whole channel entanglement breaking, so the usual bound of $2/3$ applies. The second benchmarks recovery for a specified dynamics, without a classical-record alternative. In the last the alternative is a classical memory for the whole environment. Here every other path may stay quantum, so the threshold depends on how much those paths can reach the readout.

The same question arises in witnesses of nonclassicality. If a mediator can entangle two quantum probes by local interactions alone, it must be nonclassical~\cite{Bose2017,MarlettoVedral2017PRL,MarlettoVedral2020}. The argument needs locality, meaning that no other path may connect the probes~\cite{DiPietra2024Locality}, and quantitative witnesses of mediated interactions assume this structure~\cite{Ganardi2024}. In practice, leftover couplings are suppressed, for example by a conducting shield, and their effect is computed for specific geometries~\cite{vandeKamp2020,ShieldStability2026}. Witnesses that tolerate unknown interactions have also been proposed~\cite{Chevalier2020}.

In this work we ask the question for a declared target mode at a declared time, without assuming anything about the dynamics of the target. The null hypothesis is a target whose role in retrieval could be played by a classical record, while every other path of the device may carry quantum information. We do not expect a real device to hide a key on purpose. The standard is the one used in tests with untrusted devices~\cite{Rosset2018}: a claim about the target must hold for every device compatible with the data, and a strongly coupled neighbour can keep the state elsewhere without any design. We first show that the natural test, disturbing the target and watching the correlations disappear, proves only that the target was \emph{necessary} (Sec.~\ref{sec:nogo}). We then bound what the other paths can contribute, first in general (Sec.~\ref{sec:general}) and then sharply for the passive readouts used in practice (Sec.~\ref{sec:sharp}). Recovery from the target alone is a separate question, which needs a calibrated reset (Sec.~\ref{sec:reset}).

\subsection*{Contributions}
Our main results, and the assumptions they rest on, are the following.
\begin{itemize}
\item \emph{Necessity is not storage} (Lemma~\ref{lem:key} and Example~\ref{ex:reverse}). Disturbing the target cannot reveal where the state was held, and a violation of our criterion shows a nonclassical role of the target, which is weaker than recovery from the target alone.
\item \emph{Sharp thresholds for a calibrated passive spectator} (Theorems~\ref{thm:qubitlossy} and~\ref{thm:cvlossy}, Proposition~\ref{prop:converse}). The ceiling $(1+w)/2$ for a fixed single-rail readout, and the boundary $\eta-n_{\rm add}>w$ for heterodyne readout of a Gaussian attenuator, hold for any port state that is not entangled with the reference and the spectator, and neither can be improved.
\item \emph{Recovery from the target alone} (Theorem~\ref{thm:reset} and Example~\ref{ex:assist}). A reset error bounded as a channel distance, not as the population removed from a spectator, turns the measured Bell fidelity into a lower bound on what the target alone can return.
\item \emph{Copiable records} (Theorem~\ref{thm:readers}). A tight bound for $k$ readers gives a version of the test that uses quantum theory only for the reference and the readers.
\item \emph{Calibration and devices} (Secs.~\ref{sec:calibration} and~\ref{sec:devices}). The spectator transmissivity $w$ follows from an independent measurement of the transfer from target to readout, which for a bulk acoustic resonator can be bounded, for a declared band around the target, from the hold-time dependence of a write--read sequence. A model with published parameters predicts that such a device can pass the test under a stated error budget.
\end{itemize}
Throughout, quantum theory is assumed for the source, the reference, the readout and the measurements. Section~\ref{sec:outlook} collects the limits of the method.

\section{Setting}
\label{sec:setting}

\begin{figure*}[t]
\centering
\includegraphics[width=\textwidth]{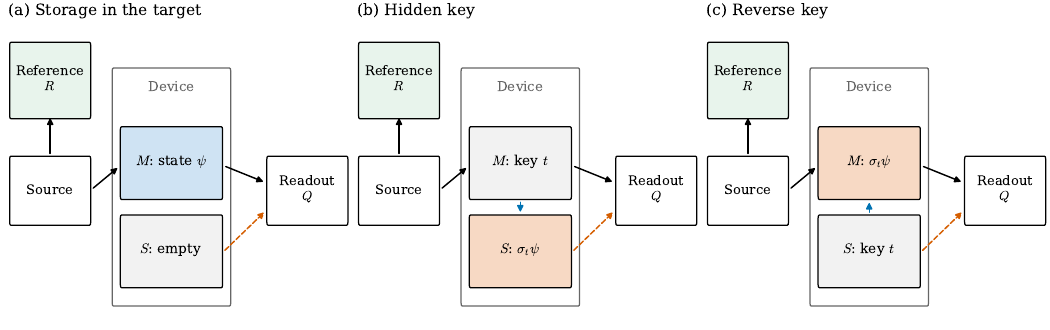}
\caption{Three devices that all return the state. A source prepares an entangled state; the reference $R$ is kept apart and $W$ is written into a device that contains a target mode $M$ and a spectator $S$. A fresh mode $Q$ reads the device out. (a)~The state is stored in $M$. (b)~Hidden key: the Pauli-encrypted state $\sigma_t\psi$ is stored in $S$ and only the classical key $t$ in $M$; at readout the key decrypts the spectator. (c)~Reverse key: the encrypted state is in $M$ and the key in $S$. Resetting $M$ to a fixed state destroys perfect retrieval in all three. The dashed arrow is the spectator path; it carries quantum information in (b) and a classical record in (c).}
\label{fig:setup}
\end{figure*}

Figure~\ref{fig:setup} shows the protocol. A trusted source prepares a state $\psi_{RW}$. The reference $R$ is kept isolated. The other half, $W$, is written into a device $D$ at time $t_W$. The device contains the declared target mode $M$ and everything else, which we call $\Ebar$: other mechanical modes, defects, the cavity field, control circuitry, and any path that bypasses $M$. At time $t_R$ the device is read out into a fresh mode $Q$, and $R$ and $Q$ are measured jointly.

We declare an attribution time $t_A$ between writing and reading. With the fresh readout mode $Q_0$ prepared in vacuum, the device process splits at this time into a write map and a read map,
\begin{equation}
\begin{gathered}
\mathcal D=\mathcal R_0\circ\mathcal W,\qquad \mathcal R_0(X)=\mathcal R\big(X\otimes\proj0_{Q_0}\big),\\
\mathcal W: W\to M\otimes\Ebar,\qquad
\mathcal R: M\otimes\Ebar\otimes Q_0\to Q .
\end{gathered}
\label{eq:process}
\end{equation}
We make no assumption about the inner workings of $\mathcal W$ or $\mathcal R$. Classical feed-forward and initial correlations may survive between writing and reading.

The question is whether $M$ played a nonclassical role at $t_A$. The first definition states the null hypothesis.

\begin{definition}[Classical target]
\label{def:classical}
The target $M$ is classical at $t_A$ if the process admits a realisation in which all influence of $M$ on the readout passes through a classical register $T$:
\begin{align}
(\mathrm{id}_R\otimes\mathcal W)(\psi_{RW})&=\sum_t p_t\,\proj{t}_T\otimes\tau_t^{R\Ebar},\label{eq:cq}\\
\mathcal R\big(\proj{t}_T\otimes\omega_{\Ebar}\otimes\proj{0}_{Q_0}\big)&=\Lambda_t(\omega_{\Ebar}),\label{eq:Lambda}
\end{align}
with $p_t\ge0$, $\sum_tp_t=1$, and normalised states $\tau_t$ for every $t$ with $p_t>0$.
\end{definition}

The register may hold any classical data: a key, measurement outcomes, or an estimate of the input. The states $\tau_t$ are arbitrary, so $\Ebar$ may hold quantum information and may be entangled with $R$, and the register can select a different channel $\Lambda_t$ on each branch. In the language of constructor theory, the definition says that the attributes of $M$ relevant to the readout form a single copiable variable~\cite{MarlettoVedral2020,MarlettoDeutschVedral2026}.

The null must be fixed before it is optimised. The physical port labels, the timing, the initial resources and the calibration data are common to all realisations, and an experimental bound must hold for every realisation compatible with those data and for every value of $t$. In a prepare-and-measure test, a single write instrument and a single family of read maps must generate the branch states for all secret choices of probe. Fitting a separate realisation to each probe would weaken the question.

The second definition measures how much quantum information the other paths can pass to the readout.

\begin{definition}[Rival access]
\label{def:delta}
For each classical value $t$, let $\Lambda_t$ be the channel from $\Ebar$ to $Q$ in Eq.~\eqref{eq:Lambda}. The rival access is
\begin{equation}
\delta=\sup_t\ \inf_{\Phi\in\EB}\ \sup_{\tau\in\mathcal A}\ \tfrac12\big\|\big(\mathrm{id}_R\otimes(\Lambda_t-\Phi)\big)(\tau)\big\|_1,
\label{eq:delta}
\end{equation}
where $\EB$ is the set of entanglement-breaking channels and $\mathcal A$ is an admissible set of joint inputs on $R\Ebar$, the same for every $t$.
\end{definition}

Equation~\eqref{eq:delta} is a restricted channel distance. When $\mathcal A$ contains all joint inputs with an arbitrary reference, $\delta$ is the largest half-diamond-norm distance of any $\Lambda_t$ from the entanglement-breaking set. Two features matter. First, the supremum runs over every classical setting of $M$. A classical register can switch the channel that the spectator sees, as the hidden key below does, so calibrating the spectator path with the target idle is not enough. Second, the admissible set must contain every conditional state $\tau_t$. A bound on the mean energy averaged over runs does not ensure this, because rare high-energy branches remain possible. A uniform bound on every branch, such as a cutoff on the excitation number, does. We write $\delta^U$ for an upper confidence bound on $\delta$ obtained from calibration.

\section{Necessity is not storage}
\label{sec:nogo}

A natural way to test whether $M$ held the state is to disturb $M$ during the hold and check that the recovered correlations disappear. The disturbance must be specified, since dephasing in the number basis leaves a key stored in that basis intact. For the hidden key we take the disturbance to be erasure of the classical content of $M$, and for a storing device a randomisation of its phase. Even with these different controls, the test cannot work.

\begin{lemma}[Hidden key]
\label{lem:key}
For a qubit source there is a device whose target is classical in the sense of Definition~\ref{def:classical} and for which (i) the normal run returns a perfect Bell state, (ii) erasing the content of $M$ makes the output of $RQ$ separable, and (iii) the rival access is $\delta=1/2$ when Bell inputs are admissible, so that the Bell fidelity can reach $1$.
\end{lemma}

\begin{proof}
The write map draws a key $t$, applies a Pauli operator $\sigma_t$ to the input, stores the result in a spectator $S\subset\Ebar$, and writes $t$ into $M$. The read map applies $\sigma_t$ to $S$ and swaps $S$ into $Q$. With the key, the output is the input. With a uniform two-bit key, erasing it gives the Pauli twirl of the Bell state, $\one/4$, with Bell fidelity $1/4$. A one-bit key $t\in\{I,Z\}$ already suffices: erasing it gives complete dephasing, an entanglement-breaking channel with Bell fidelity $1/2$. Each $\Lambda_t$ is a unitary channel $\mathcal U_t$. Compare it with the entanglement-breaking channel $\mathcal U_t\circ\mathcal D_Z$, where $\mathcal D_Z(\rho)=(\rho+Z\rho Z)/2$; by unitary invariance their half-diamond distance equals that of the identity from $\mathcal D_Z$, which is $1/2$. The Bell fidelity gives the matching lower bound against every entanglement-breaking channel, whose ceiling is $1/2$. Hence $\delta=1/2$.
\end{proof}

The construction is the private quantum channel~\cite{Ambainis2000}, used here as a worst-case example. It shows that a large drop in correlations under a disturbance of $M$ proves only that $M$ was \emph{necessary}. Pal \emph{et al.}~\cite{Pal2021} demonstrated a related false positive experimentally, showing how a monitored classical mediator can localise entanglement that was already present in correlated initial states.

The two kinds of device can even give identical data under the same control. Let a hidden-key device store $Z^t\rho Z^t$ in the spectator, with a uniform bit $t$, and keep $t$ in the orthogonal target states $\ket\pm$. The normal read measures $X_M$ and decodes. Dephasing $M$ in its number basis maps both key states to $\one/2$, so the controlled channel is $\mathcal D_Z$, exactly as for a device that stores the qubit in $M$ and is dephased in the same way. Both normal runs implement the identity, so even full channel tomography of the normal and controlled runs cannot tell the two devices apart.

For continuous variables the same device can be built with finite energy. Store $D(\xi)\rho D(\xi)^\dagger$ in $S$, with $\xi$ a complex Gaussian variable of variance $\mathbb E|\xi|^2=V$, and write $\xi$ into $M$ as a classical amplitude. Without the key, the readout sees a classical additive-noise channel of variance $V$, which breaks entanglement when $V\ge 1$ in vacuum units~\cite{Holevo2008}. One extra quantum of mean occupation in the spectator is thus enough to defeat the disturbance test, although reading a real-valued key perfectly is itself an idealisation.

The placement of key and state can also be reversed.

\begin{example}[Reverse key]
\label{ex:reverse}
Store the qubit, encrypted with a uniform four-Pauli key, in $M$ and the key in the spectator. Then $\rho_{RM}=\one/4$, yet reading the key and correcting $M$ returns a perfect Bell state. The spectator carries only classical data. With a one-bit $\{I,Z\}$ key, $\rho_{RM}$ is instead separable but classically correlated.
\end{example}

This device can pass the tests of the following sections, because no classical record in $M$ could replace the encrypted qubit, so its target does play a nonclassical role. The example also marks the limits of a violation. A violation shows that the declared target had a nonclassical role in retrieval, given the calibrated alternatives. It does not show that $M$ alone was entangled with $R$, that the state could be recovered from $M$ alone, or that $M$ held the state throughout the hold. Section~\ref{sec:reset} gives a way to establish the first two.

\section{A general bound}
\label{sec:general}

The hidden key shows that attribution needs a bound on the other paths. The next lemma turns any such bound into a statement about the measured state.

\begin{lemma}[Reduction to separability]
\label{lem:reduction}
If $M$ is classical at $t_A$, the rival access is $\delta$, and every conditional state $\tau_t$ lies in the admissible set, then the output state satisfies $D(\rho_{RQ},\SEP)\le\delta$, where $D$ is the trace distance.
\end{lemma}

\begin{proof}
By Eqs.~\eqref{eq:cq} and~\eqref{eq:Lambda}, $\rho_{RQ}=\sum_t p_t(\mathrm{id}\otimes\Lambda_t)(\tau_t)$. For any $\epsilon>0$, replace each $\Lambda_t$ by an entanglement-breaking channel $\Phi_t$ within $\delta+\epsilon$ of it. The resulting state is separable, because an entanglement-breaking channel on one side always produces a separable output. Convexity of the trace distance gives $D(\rho_{RQ},\SEP)\le\delta+\epsilon$, and $\epsilon$ is arbitrary.
\end{proof}

For any score operator $0\le X\le\one$ whose largest value on separable states is $b$, a classical target therefore gives $\langle X\rangle\le\min(1,b+\delta)$. The score must be bounded, because a variance-based witness can be shifted by an arbitrary amount through rare, high-energy events, which trace distance alone cannot control.

\paragraph{Qubit readout.} For a Bell state the natural score is the Bell fidelity $F_e=\langle\Phi^+|\rho_{RQ}|\Phi^+\rangle$.

\begin{theorem}
\label{thm:qubit}
Every state with a positive partial transpose has $F_e\le 1/2$. Hence a classical target gives $F_e\le\tfrac12+\delta$.
\end{theorem}

The proof is one line: $(\proj{\Phi^+})^{T_Q}=\mathbb F/2$, where $\mathbb F$ is the swap on the two-qubit code, extended by zero outside it. When no isolated reference is available, the same bound applies to a trace-preserving qubit channel tested with Haar-random inputs or an exact qubit 2-design, through $F_{\rm avg}=(2F_e+1)/3$. If the output can leave the qubit code, this becomes $3F_{\rm avg}=2F_e+p_{\rm code}$, where $p_{\rm code}$ is the probability of remaining in the code for a maximally mixed input.

\paragraph{Continuous-variable readout.} Most electromechanical experiments use Gaussian states and heterodyne detection. We send one arm of a two-mode squeezed vacuum through the device and heterodyne both $R$ and $Q$ with independently calibrated detectors, obtaining complex outcomes $\alpha$ and $\beta$ normalised so that a vacuum outcome has $\mathbb E|\alpha|^2=1$. For each shot we compute the bounded score
\begin{equation}
X=\exp\!\big(-s\,|\beta-g\alpha^*|^2\big),\qquad s>0,\ g\ge 0,
\label{eq:score}
\end{equation}
where $g$ compensates for the readout gain and $s$ sets how strongly a mismatch is penalised.

\begin{theorem}
\label{thm:cv}
Every state with a positive partial transpose has
\begin{equation}
S=\mathbb E[X]\le b_{g,s}=\frac{1}{1+s(1+g^2)},
\label{eq:ceiling}
\end{equation}
with equality for the two-mode vacuum. Hence a classical target gives $S\le b_{g,s}+\delta$.
\end{theorem}

The proof is given in Appendix~\ref{app:cv}. The partial transpose conjugates the coherent-state label of the readout, and a beam-splitter rotation then turns the score operator into a single-mode Gaussian operator whose largest eigenvalue is $b_{g,s}$. The bound covers non-Gaussian states, such as the phase-scrambled outputs of a control run. Namiki gave a closely related coherent-state criterion, built from the same partial transposition, beam splitter and Gaussian weight~\cite{Namiki2013}. Theorem~\ref{thm:cv} is its form for a bounded score of two heterodyne records.

The score detects every phase-insensitive Gaussian attenuator that does not break entanglement. Consider a two-mode squeezed source with $N>0$ photons per arm, sent through an attenuator with transmissivity $\eta$ and added output noise $n_{\rm add}$, measured in output-referred photons. A gain $g$ with a positive margin $S-b_{g,s}$ exists exactly when $n_{\rm add}<\eta$, which is the condition for the channel not to break entanglement~\cite{Holevo2008} (Appendix~\ref{app:cv}).

\paragraph{Statistics.} Because $X\in[0,1]$, a one-sided Hoeffding bound turns the sample mean of $m$ independent shots into a lower confidence bound $S^L=\hat S-\sqrt{\ln(1/\alpha_{\rm sig})/(2m)}$ at error probability $\alpha_{\rm sig}$. Certification requires $S^L$ to exceed the ceiling evaluated at the calibrated upper bounds, for instance $b+\delta^U$ at calibration error probability $\alpha_{\rm cal}$, so that the overall error probability is at most $\alpha_{\rm sig}+\alpha_{\rm cal}$. A confidence radius of $0.03$ at $\alpha_{\rm sig}=10^{-3}$ needs $3838$ shots. The probability of detecting a true positive margin needs a separate power calculation. The parameters $g$ and $s$ must be fixed in advance or trained on separate shots, and a fidelity reconstructed by tomography needs its own interval. If a spectator keeps memory between runs, the null must hold conditionally on the history of earlier trials, and a martingale bound replaces Hoeffding's.

Every attempted trial must be used, with inconclusive or missing trials scored as $X=0$. The bounds of this section apply to unconditional scores of a calibrated trace-preserving process, including any deterministic decoder within it. A heralded subset cannot be tested against $\tfrac12+\delta$. For example, a spectator that passes its qubit perfectly on a flagged tenth of the trials gives conditional Bell fidelity one, although its full flagged channel is only $0.05$ from an entanglement-breaking one. For an output-local success outcome ${\rm ok}$ included in the calibration, the valid statement is $p_{\rm ok}(F_{e|{\rm ok}}-\tfrac12)\le\delta$, and more generally $p_{\rm ok}(\mathbb E[X|{\rm ok}]-b)\le\delta$ for a separability-preserving success operation.

\section{Sharp thresholds for a calibrated passive spectator}
\label{sec:sharp}

Lemma~\ref{lem:reduction} controls every possible measurement at once, so it is loose for any single one. A direct bound on the score actually measured is tighter. For a qubit with a pure-loss spectator path of transmissivity $w$, the general bound with the comparison channel of Eq.~\eqref{eq:deltaw} below gives $\tfrac12+w$, whereas the direct bound gives $\tfrac12+w/2$. For heterodyne data the difference is far larger, as the comparison at the end of this section shows. We now derive such bounds for the passive readouts used in practice.

\paragraph{Null model.} On each classical branch $t$, the quantum part of the read is a passive beam splitter that sends the effective spectator mode into the readout with power transmissivity $u_t\le w$. Its second input port $E$ may hold any state chosen from the record, such as vacuum, a coherent state, or a squeezed, number or cat state. We reserve ``pure loss'' for the vacuum case. On each branch we require only that the input be separable across the cut $RS\!:\!E$. Preparing the port independently of the reference and the spectator is sufficient, and a separable input may still carry classical correlations across the cut. The joint state of the reference and the spectator is arbitrary and may depend on $t$. This is the structure of a passive linear readout, Eq.~\eqref{eq:linear} below, in which all spectator modes combine into one effective mode and a classical target enters through the second port.

Both readouts allow a known phase rotation and a record-dependent displacement directly after the beam splitter. The Bell test also allows a final unitary that preserves the single-rail code, whereas the heterodyne test detects the corrected optical mode directly, with only the phase rotation and the displacement applied. Joint quantum resources shared across the cut, a general decoder that maps higher output levels into the code, and postselection lie outside the model.

\begin{theorem}[Qubit threshold]
\label{thm:qubitlossy}
Score the projector onto $\ket{\Phi^+}=(\ket{0_R0_Q}+\ket{1_R1_Q})/\sqrt2$ on the full output space, with zero weight outside the single-rail code $\{\ket0,\ket1\}$ of $Q$, on every trial. Under the null model, a classical target gives
\begin{equation}
F_e\le\frac{1+w}{2},
\label{eq:qubitlossy}
\end{equation}
for any spectator occupation and any port state. The bound is attained with a vacuum port.
\end{theorem}

\begin{proof}[Proof sketch]
Fix a branch with transmissivity $u$ and, by convexity, a pure product input $\ket\psi_{RS}\ket\phi_E$. Optimising the Bell amplitude over the spectator state reduces the problem to the output of the reverse beam splitter, fed with an equal mixture of vacuum and one photon in one input and an arbitrary test state in the other. The overlap of that output with $\ket\phi$ is a quadratic form on product vectors, given by a radial operator on one relative mode with eigenvalues $h_0=(1+u)/2$ and $h_n=h_0[(-u)^n+n(1-u)(-u)^{n-1}]$ for $n\ge1$. Since $|h_n|\le h_0$, the bound holds for every port state (Appendix~\ref{app:qubit}). Code-preserving corrections rotate only the reference, a displacement after the splitter can be moved to the spectator input for $u>0$, and at $u=0$ the output is separable from $R$. The bound increases with $u$, so it holds for mixtures of branches. With a vacuum port, the input $(\ket{00}+\sqrt w\ket{11})/\sqrt{1+w}$ of reference and spectator attains it; with a fixed Bell source, a two-outcome write instrument does (Appendix~\ref{app:qubit}).
\end{proof}

The ideal hidden key has $w=1$, so its ceiling is $1$ and it is never certified. The one-use optimal singlet fraction of a fixed qubit channel is known~\cite{PalBandyopadhyayGhosh2014}. Here the channel is not fixed, because the adversary chooses the port state, which has unbounded support. In the prepare-and-measure form, a trace-preserving qubit channel with a classical target satisfies $F_{\rm avg}\le(2+w)/3$.

Theorem~\ref{thm:qubitlossy} also contrasts with environment-assisted communication, where a well-chosen nonclassical port state raises the capacity of a beam splitter once encoding and decoding are optimised~\cite{LamiEtAl2020,WangJiang2025,VossEtAl2026}. At transmissivity $0.3$ with a one-photon port, for instance, optimised encoding and decoding reach an entanglement fidelity of about $0.78$~\cite{VossEtAl2026}, whereas Theorem~\ref{thm:qubitlossy} caps the raw single-rail readout at $0.65$ for every port state. The improvement comes from a decoder that maps higher output levels back into the code. For the fixed readout considered here, no port state helps.

\paragraph{Every trial counts.} The fixed readout and the unconditional scoring are essential. Send one half of a Bell state through pure loss with survival $u$, and keep only the trials in which the filter $\sqrt u\proj0+\proj1$ succeeds. This happens with probability $u(3-u)/2$, and the kept trials have Bell fidelity $2/(3-u)$, which at $u=1/4$ is $8/11\approx0.73$, above the unconditional ceiling $5/8$.

Imperfect independence can be budgeted. If on branch $t$ the input is within trace distance $\kappa_t$ of the separable cut and the read is within $\epsilon_{{\rm read},t}$ of the model, the ceiling becomes $\min\{1,\sum_tp_t[(1+u_t)/2+\kappa_t+\epsilon_{{\rm read},t}]\}$.

\begin{figure}[t]
\centering
\includegraphics[width=\columnwidth]{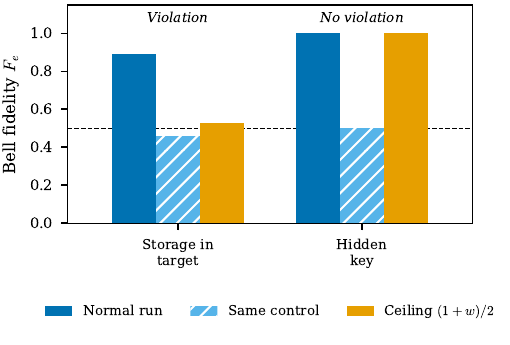}
\caption{Disturbing the target cannot separate the two devices; the threshold of Theorem~\ref{thm:qubitlossy} can. Blue: Bell fidelity of the normal run. Light blue, hatched: fidelity after the same control on the target in both devices, a randomisation of its phase in the number basis just before the read; the hidden key here keeps its key in the target states $\ket\pm$ (Sec.~\ref{sec:nogo}). Orange: the ceiling $(1+w)/2$, with $w$ counting all paths other than the target. Italic labels give the predicted outcome of the test. Left: the bulk acoustic device of Sec.~\ref{sec:devices}, which stores the state in the target (model of Ref.~\cite{vonLupke2022}, square pulses, $2~\mu$s hold, $w\approx0.06$). Right: an ideal hidden key, $w=1$. Dashed line: the separable value $1/2$.}
\label{fig:criterion}
\end{figure}

To test the threshold on concrete devices, Fig.~\ref{fig:criterion} applies it to two models: the bulk acoustic device of Sec.~\ref{sec:devices}, which stores the state in its target, and an ideal hidden key. The control on the target lowers the fidelity in both, so disturbance cannot tell them apart. The threshold can, because it also asks how much the other paths could have carried.

For heterodyne readout the corresponding ceiling depends on the gain $g$ of the score.

\begin{theorem}[Heterodyne threshold]
\label{thm:cvlossy}
For the score of Eq.~\eqref{eq:score}, a classical target with a spectator path of transmissivity at most $w$ gives
\begin{equation}
\mathbb E[X]\le b_w(g,s)=\frac{1}{1+s\,[1+(g^2-w)_+]},
\label{eq:bw}
\end{equation}
where $(x)_+=\max(x,0)$. This holds under the same null model as Theorem~\ref{thm:qubitlossy}, with heterodyne detection applied directly to the output after the known phase rotation and displacement, for any port state. With a vacuum port the bound is sharp when the input energy and the reference marginal are unrestricted.
\end{theorem}

The proof (Appendix~\ref{app:cv}) rests on one identity. Heterodyning the output of a beam splitter of transmissivity $u$ is equivalent to heterodyning both of its inputs, with outcomes $z$ and $y$, and forming $\beta=\sqrt u\,z+\sqrt{1-u}\,y$. Conditional on $z$, the reference and the second port are left in a separable state, a product state once the input is refined into product components as in Appendix~\ref{app:cv}, and the separable ceiling of Theorem~\ref{thm:cv} applies to them. Conditional instead on $\alpha$, the score is a one-mode Gaussian kernel with largest eigenvalue $1/(1+s)$. The smaller of the two bounds is $b_u$. With a vacuum port, a two-mode squeezed state of reference and spectator attains it, in the limit of infinite squeezing when $g^2=u>0$; at $u=g=0$ the vacuum suffices. At $w=0$, Eq.~\eqref{eq:bw} reduces to the separable ceiling of Eq.~\eqref{eq:ceiling}.

The threshold has a simple form for the attenuator channels of practice.

\begin{proposition}[Boundary]
\label{prop:converse}
Let a two-mode squeezed source with $N>0$ photons per arm pass through a phase-insensitive Gaussian attenuator with transmissivity $\eta$ and added output noise $n_{\rm add}$. (i) Some $g,s$ give $\mathbb E[X]>b_w(g,s)$ if and only if
\begin{equation}
\eta-n_{\rm add}>w .
\label{eq:boundary}
\end{equation}
(ii) If $\eta-n_{\rm add}\le w$, then within this one-use model a device that uses only the spectator reproduces all end-to-end input--output statistics, so no measurement of any kind can certify the target.
\end{proposition}

\begin{proof}
(i) For $g^2\le w$ the bound already exceeds the score of the attenuator. For $g^2>w$ the mismatch variance of that score exceeds the one in the denominator of $b_w$ by $N\big(g-\sqrt{\eta(N+1)/N}\big)^2+n_{\rm add}-\eta+w$, whose minimum over $g$ is negative exactly when Eq.~\eqref{eq:boundary} holds (Appendix~\ref{app:cv}). (ii) For $0<w<\eta$, let the write map amplify the input with a quantum-limited amplifier of gain $G=\eta/w$ and store it in the spectator, which the read sends through $\mathcal L_w$. The net transmissivity is $\eta$ and the added noise is $w(G-1)=\eta-w\le n_{\rm add}$; random displacements supply any additional noise. For $0<\eta\le w$, an attenuator of transmissivity $\eta/w$ before the spectator path suffices, again with random displacements for any excess noise; for $\eta=0$ the output is prepared from classical data alone. At $w=0$ the condition $n_{\rm add}\ge\eta$ makes the channel entanglement breaking: heterodyne the input, prepare $\ket{\sqrt\eta\,\gamma}$ from its outcome $\gamma$, and add a random displacement of variance $n_{\rm add}-\eta$, all of which uses only classical communication.
\end{proof}

The construction in part~(ii) uses allowed classical feed-forward, and the amplifier is not essential to it. For $0<w<\eta$, split the input on a beam splitter of transmissivity $T=w/\eta$, store the transmitted part in the spectator, heterodyne the tapped part and keep the outcome $m$ in the target. At read, send the spectator to the readout through the spectator path of transmissivity $w$ and displace the output by $\sqrt{\eta-w}\,m$. The output is $\sqrt\eta\,a+\sqrt{1-w}\,e+\sqrt{\eta-w}\,z^\dagger$ with $e$ and $z$ in vacuum, which is the boundary channel (Appendix~\ref{app:cv}). This passive write stores only the fraction $w/\eta$ of the input power. At $\eta=0.6$, $w=0.3$ and $N=0.5$ the spectator holds $0.25$ photons, against $GN+G-1=2$ for the amplifier. A write-energy constraint can therefore exclude particular realisations, but showing that it moves the boundary would require a bound over all admissible instruments.

Linear-optical splitting with measurement feed-forward is an established technique~\cite{JosseEtAl2006}. The amplifier-and-loss factorisation of a thermal attenuator is due to Rosati, Mari and Giovannetti~\cite{Rosati2018}, and at $w=1/k$ the boundary agrees with the Gaussian $k$-extendibility condition~\cite{Lami2019}. What Theorem~\ref{thm:cvlossy} adds is a direct link between a bounded score of two heterodyne records and a channel that a classical target can simulate exactly, at any calibrated $w$ and for finite squeezing of the source. Note that the boundary in Eq.~\eqref{eq:boundary} does not depend on the source strength $N$, which sets only the size of the margin.

\begin{figure}[t]
\centering
\includegraphics[width=\columnwidth]{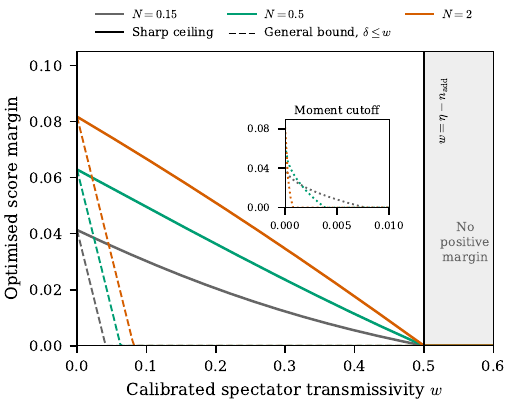}
\caption{Heterodyne route: largest score margin, optimised over $g$ and $s$, against the calibrated spectator transmissivity $w$. Channel: $\eta=0.6$, $n_{\rm add}=0.1$; source strengths $N$ as labelled (photons per arm). Solid: margin against the sharp ceiling $b_w$ of Theorem~\ref{thm:cvlossy}; it closes at $w=\eta-n_{\rm add}=0.5$ for every $N$, and the shaded region has no positive margin. Dashed: margin against the general bound $b_{g,s}+\delta$ with $\delta\le w$ from Eq.~\eqref{eq:deltaw}, under the same pure-loss assumption. Inset: the general bound with the moment cutoff of Proposition~\ref{prop:linear}, using independent thermal occupations $N$ and $0.02$ as an illustrative input model.}
\label{fig:sharp}
\end{figure}

To compare the bounds under the same assumptions, Fig.~\ref{fig:sharp} shows the largest score margin against $w$. With the general bound and $\delta\le w$, certification fails above $w\approx0.04$--$0.08$, depending on the source. With the moment cutoff it fails already above $w\approx0.008$ for the weakest source shown, and earlier for stronger sources, whose larger second moment inflates the bound. With the sharp ceiling the margin stays positive for every $w<0.5$ and vanishes at $w=0.5$, where Eq.~\eqref{eq:boundary} holds with equality. Small margins need many shots. At $N=0.5$ and $w=0.49$ the margin is $0.0011$, and a Hoeffding radius equal to it needs about $2.9\times10^6$ shots at $\alpha_{\rm sig}=10^{-3}$, before any calibration allowance.

\section{Recovery from the target alone}
\label{sec:reset}

The reverse key shows that a nonclassical role of $M$ does not imply that the state can be recovered from $M$ alone. A reset of the other paths just before readout can test the stronger claim. In bulk acoustic devices, engineered beam-splitter interactions between phonon modes~\cite{vonLupke2024} could dump the content of the spectators into a lossy mode. The full error of such a reset would then have to be measured.

To state the test precisely, let $\mathcal P$ be the implemented reset, applied at $t_A$ to every system other than $M$ that can reach the readout, including classical keys, apparatus memory and quantum paths. Compare it with the ideal reset
\begin{equation}
\mathcal P_0(\rho_{M\Ebar})=\mathcal N_M\big(\tr_{\Ebar}\rho_{M\Ebar}\big)\otimes\omega_{\Ebar},
\label{eq:reset}
\end{equation}
where $\omega_{\Ebar}$ is a fixed state and $\mathcal N_M$ is a fixed, possibly noisy, operation on the target, both independent of the input and of the history of the tested realisation.

\begin{theorem}[Reset]
\label{thm:reset}
Suppose that $\tfrac12\|\mathcal P-\mathcal P_0\|_\diamond\le\epsilon_{\rm reset}$ on the admissible joint inputs, including their correlations with $R$. Let $F_{\rm purge}$ be the Bell fidelity measured after the reset. Then
\begin{equation}
F_{\rm recover}(M)\ \ge\ F_{\rm purge}-\epsilon_{\rm reset} ,
\label{eq:recover}
\end{equation}
where $F_{\rm recover}(M)=\sup_{\mathcal C}\langle\Phi^+|(\mathrm{id}\otimes\mathcal C)(\rho_{RM})|\Phi^+\rangle$ and the supremum runs over channels $\mathcal C$ from $M$ to $Q$. In particular, $F_{\rm purge}^L>\tfrac12+\epsilon_{\rm reset}^U$, with simultaneous lower and upper confidence bounds, certifies that $\rho_{RM}$ is entangled.
\end{theorem}

\begin{proof}
After the ideal reset, the read map acts on $M$ and on a fixed state of $\Ebar$, so it defines a channel from $M$ to $Q$. Its Bell fidelity is at most $F_{\rm recover}(M)$. The actual reset changes the output by at most $\epsilon_{\rm reset}$ in trace distance, and the Bell fidelity changes by no more. The last statement follows from Theorem~\ref{thm:qubit}.
\end{proof}

The same argument works for any bounded score with its separable ceiling, and it gives $D(\rho_{RM},\SEP)\ge\max(0,F_{\rm purge}-\tfrac12-\epsilon_{\rm reset})$. Allowing a noisy $\mathcal N_M$ is useful, because a reset that also attenuates the target then lowers the statistical power of the test without breaking its logic.

The reset error must be a channel distance. The fraction of spectator population that a reset removes is not enough, as the following device shows.

\begin{example}[Assistance]
\label{ex:assist}
Write $\ket0_W\mapsto\ket{0_M1_S}$ and $\ket1_W\mapsto\ket{1_M0_S}$, so that a Bell input gives $(\ket{0_R0_M1_S}+\ket{1_R1_M0_S})/\sqrt2$. Then $\rho_{RM}=(\proj{00}+\proj{11})/2$ is separable, and $F_{\rm recover}(M)=1/2$. Suppose a reset removes a fraction $P$ of the spectator's population, leaving pure loss with survival $u=1-P$. Measuring the residual spectator in the $X$ basis and applying $Z$ to $M$ on the minus outcome gives $F_{\rm purge}=(1+\sqrt u)/2$. At $P=0.75$ this is $0.75$.
\end{example}

The phase lives in correlations among $R$, $M$ and $S$, and a measurement on the residual spectator unlocks entanglement that $R$ and $M$ do not share by themselves. This is entanglement of assistance~\cite{SmolinVerstraeteWinter2005}. Any threshold built from the removed population without a calibrated channel model, such as one obtained by using the residual population $1-P$ as $w$ in Theorem~\ref{thm:qubitlossy}, can therefore give a false positive, because Theorem~\ref{thm:qubitlossy} bounds a classical role of $M$, not recovery from $M$.

A valid threshold uses the distance of the partial reset from a complete one. Suppose the only residual system is one spectator qubit undergoing amplitude damping with survival $u$, compared with replacement by vacuum, and the target map is the same in both. The exact distance is~\cite{PereiraPirandola2021}
\begin{equation}
\epsilon_{\rm reset}=\tfrac12\|\mathcal L_u-\mathcal L_0\|_\diamond=\frac{\sqrt u}{2-\sqrt u},
\label{eq:dAD}
\end{equation}
which we also confirmed by semidefinite programming. For a bosonic spectator with unbounded occupation no such bound exists, since for a number state $\ket n$ the outputs of residual loss and of vacuum replacement are at trace distance $1-(1-u)^n\to1$. A hard cutoff is not needed, however. If every allowed branch has mean spectator occupation at most $\bar n$, then
\begin{equation}
\epsilon_{\rm reset}\le\sqrt{1-q^{2n}(1-f+fq)^2},
\label{eq:dE}
\end{equation}
with $q=\sqrt{1-u}$, $n=\lfloor\bar n\rfloor$ and $f=\bar n-n$, including all correlations with the reference and the target (Appendix~\ref{app:linear}). At integer $\bar n$ this is $\sqrt{1-(1-u)^{\bar n}}$. The energy-constrained norm is treated in Ref.~\cite{Shirokov2018}, and the underlying fidelity problem for loss channels was solved by Nair~\cite{Nair2018}. Both bounds assume that this spectator loss is the entire reset discrepancy, with the same target operation in both resets.

\begin{figure}[t]
\centering
\includegraphics[width=\columnwidth]{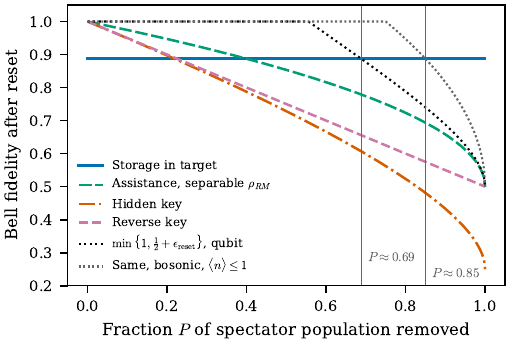}
\caption{Bell fidelity after a partial reset that removes a fraction $P$ of the population of a single-qubit spectator, modelled as amplitude damping with survival $1-P$. Solid: a device that stores the state in the target; the reset also removes $1\%$ of the target population. Long dashes: the device of Example~\ref{ex:assist}, whose reference--target state is separable, read with the spectator measurement described there. Dash-dotted: the hidden key, $F_e=(1+\sqrt{1-P})^2/4$. Short dashes: the reverse key with a one-bit key stored in the spectator, $F_e=1-P/2$. Black dotted: the threshold $\min\{1,\tfrac12+\epsilon_{\rm reset}\}$ with Eq.~\eqref{eq:dAD}, flat at one for $P\le5/9$. Grey dotted: the same with Eq.~\eqref{eq:dE} for a bosonic spectator of mean occupation at most one. Only the storing device crosses them, at $P\approx0.69$ and $0.85$. Parameters as in Fig.~\ref{fig:criterion}.}
\label{fig:reset}
\end{figure}

To illustrate the reset test, Fig.~\ref{fig:reset} compares the Bell fidelity after a partial reset with this threshold. Only the storing device crosses it. With $F_{\rm purge}\approx0.888$ after its $1\%$ target loss, it is certified once $P$ exceeds $0.688$, or $0.700$ if a further independent error of $0.01$ is budgeted. With only the mean bound $\bar n\le1$ for a bosonic spectator, Eq.~\eqref{eq:dE} certifies for $P>0.850$, or $0.858$. Certification uses the strict inequality $F_{\rm purge}>\tfrac12+\epsilon_{\rm reset}$, and these cuts are rounded up from its exact crossings. The bosonic cuts are sufficient rather than necessary, because Eq.~\eqref{eq:dE} is an upper bound on $\epsilon_{\rm reset}$. The device of Example~\ref{ex:assist}, the hidden key and the reverse key never cross the threshold.

These numbers assume that every other path and classical record is reset. A key erased only probabilistically, unobserved modes, or transfer from the spectator into the target during the reset need their own joint-channel analysis. In an experiment, ordinary, reset and deliberately spectator-loaded shots should be interleaved with a hidden label, and the reset apparatus itself must be checked for any ability to keep or route a classical key.

\section{Copiable records and many readers}
\label{sec:readers}

Definition~\ref{def:classical} has a direct physical meaning, since a classical record can be copied. If the readout depended on $M$ only through such a record, many readers could each obtain the same correlations with $R$. Quantum correlations cannot be shared in this way, and the next result says how fast they must fail.

\begin{theorem}
\label{thm:readers}
Let $\ket\Psi=\sum_n\sqrt{p_n}\ket{n}_R\ket{n}_Q$ with largest Schmidt weight $p_{\max}$. If $\rho_{RQ}$ has a symmetric extension to $k$ readers, then
\begin{equation}
\bra\Psi\rho_{RQ}\ket\Psi\le p_{\max}+\frac{1-p_{\max}}{k}.
\label{eq:kreaders}
\end{equation}
The bound is attained for every Schmidt spectrum.
\end{theorem}

The proof (Appendix~\ref{app:readers}) bounds the norm of the average of $k$ projectors onto $\ket\Psi$, each acting on $R$ and one reader, and gives a symmetric state that attains it. For a Bell state, Eq.~\eqref{eq:kreaders} gives $\tfrac12+\tfrac1{2k}$, the known value~\cite{JohnsonViola2013}, and for a two-mode squeezed target with $p_{\max}=1-\lambda^2$ it gives $1-\lambda^2+\lambda^2/k$. The reference marginal of the attaining state generally differs from that of the source; Appendix~\ref{app:readers} treats a fixed marginal.

\paragraph{A constructor-theoretic reading.} Theorem~\ref{thm:readers} gives a version of the attribution test that uses quantum theory only for the reference and the readers. Assume that the readout-relevant attributes of $M$ and of the other paths together form one jointly copiable classical record, that this record can be copied locally to fresh readers and that copying tasks compose~\cite{MarlettoVedral2020}, and that the same conditional preparation can be repeated while preserving correlations with $R$. Copy the joint record $k$ times and let each reader run the same preparation. When the copied marginals are equal, the outputs can be symmetrised into a symmetric $k$-reader extension, to which Theorem~\ref{thm:readers} applies. An observed overlap above $p_{\max}+(1-p_{\max})/k$ for any finite $k$ therefore shows that one of these assumptions fails: $M$ is nonclassical, the other paths carried more than a copiable record, or copying, composition or repeatable preparation failed. A qubit fidelity of $0.7$, for example, already exceeds the three-reader ceiling $2/3$. The target is never given a Hilbert space or a dynamics. In quantum theory the statement follows from Lemma~\ref{lem:reduction} at $\delta=0$. It is exact only when the other paths carry no quantum information, because copying the key does not copy the spectator. A version that tolerates such paths would need a notion of distance between tasks within constructor theory, which we leave open. The test complements the single-probe temporal witness, whose reliance on the quantum formalism is discussed in Ref.~\cite{MarlettoDeutschVedral2026}.

\section{Calibrating the spectator transmissivity}
\label{sec:calibration}

The thresholds of Sec.~\ref{sec:sharp} need an upper bound on $w$ that holds for every classical setting of the target. For the readout used in practice this bound can be measured.

\paragraph{Linear readout.} In most devices the read map is passive and linear during the read pulse: the output mode is a linear combination of the input modes,
\begin{equation}
b_{Q}=u_{QM}\,a_M+u_{QQ}\,a_{Q_0}+\sum_{j\in\Ebar}u_{Qj}\,a_j .
\label{eq:linear}
\end{equation}
For $w>0$ the spectator modes enter only through the effective mode $e=\sum_{j\in\Ebar}u_{Qj}a_j/\sqrt w$, and the spectator transmissivity is
\begin{equation}
w=\sum_{j\in\Ebar}|u_{Qj}|^2 ;
\label{eq:weight}
\end{equation}
for $w=0$ the spectator term vanishes. A classical target enters only through the term $u_{QM}a_M$, that is, through the second input port of the beam splitter that carries $e$. A swap through a qubit coupler behaves in the same way when the device holds at most one excitation. A finite linear-response scan tests this model only on the sector it probes. It cannot exclude an arbitrary nonlinear or history-dependent process.

\paragraph{The general bound.} For the pure-loss structure with a vacuum port and $w<1$, the rival access has an energy-independent bound,
\begin{equation}
\delta\le w ;
\label{eq:deltaw}
\end{equation}
at $w=1$ only the trivial bound $\delta\le1$ holds. To see this, compare the beam splitter with the same beam splitter whose other port holds a thermal state $\tau$ of mean occupation $w/(1-w)$. The latter channel adds noise $w$ at transmissivity $w$, so it breaks entanglement~\cite{Holevo2008}. The two channels differ only in the state of one input port, so their half-diamond distance is at most $1-\langle0|\tau|0\rangle=w$.

The bound extends to any fixed Gaussian port. A real beam splitter commutes with the same centred Gaussian unitary $G$ on both inputs, so a port $G\ket0$ gives the channel $\mathcal G\circ\mathcal L_u\circ\mathcal G^{-1}$. Conjugation by unitaries preserves the distance to the entanglement-breaking set, a port displacement only displaces the output, and mixed Gaussian ports follow by convexity. Each of these comparisons replaces the port state of a fixed channel. It therefore needs a port state that is fixed once the full classical preparation record is known, and prepared independently of the reference and the spectator given that record. Refining the branches of Lemma~\ref{lem:reduction} to this record leaves its proof unchanged. Under this condition convexity covers any mixture of Gaussian port states, including the non-Gaussian equal mixture of $\ket\alpha$ and $\ket{-\alpha}$, since mixing the entanglement-breaking comparisons of the components gives one within $w$. More generally, two beam splitters that differ only in their port states are no further apart, in half-diamond distance, than those states. If the port state lies within trace distance $d$ of the closed convex hull of Gaussian states for every record, then $\delta\le\min\{1,w+d\}$.

A port state reconstructed by pooling data over records does not suffice. A port displaced at random in step with the spectator can look like a mixture of coherent states when pooled, while each preparation is a displaced two-photon state. At $w=1/5$ a decoder that uses higher output levels then reaches a Bell fidelity of about $0.73$, above $\tfrac12+w$ (Appendix~\ref{app:linear}). Theorems~\ref{thm:qubitlossy} and~\ref{thm:cvlossy} do not need this condition, because they bound the two specified scores directly for every input that is separable across $RS\!:\!E$ on each branch, classical correlations included.

When the port preparation is unrestricted, a uniform occupation constraint gives another bound. If $\langle\hat n^2\rangle\le K$ for the total excitation number of the readout path and the effective mode, then $\delta\le\min(1,\arcsin\sqrt{w}\,\sqrt K)$ (Proposition~\ref{prop:linear}). If only the mean is bounded uniformly, $\langle\hat n\rangle\le\bar n$, then $\delta\le\min(1,\sqrt{2\bar n\arcsin\sqrt w})$ (Appendix~\ref{app:linear})~\cite{Shirokov2018}.

\paragraph{Efficiency as a certificate.} Because the transformation in Eq.~\eqref{eq:linear}, completed by all its ports, is a row of a unitary matrix, its coefficients are normalised:
\begin{equation}
w=1-|u_{QM}|^2-|u_{QQ}|^2 .
\label{eq:unitarity}
\end{equation}
An independent lower confidence bound $T_M^L$ on the transfer $|u_{QM}|^2$ from the target to the readout thus gives $w^U=1-T_M^L$ for the transmissivity of all other paths together, including ones nobody has identified. A measured lower bound on $|u_{QQ}|^2$ can improve it. The calibration must state which ports hold trusted fresh vacuum and which are treated conservatively.

The transfer must be measured independently. The round-trip efficiency of writing and reading does not suffice. A device that writes only into a spectator and swaps it perfectly into the output has round-trip efficiency $1$, target transfer $0$ and $w=1$, so inferring $|u_{QM}|^2$ from the round trip is circular. What is needed is to load the target selectively, for example through a separate port or by number-resolved preparation, and to measure the complex read amplitude with the actual read pulse, bounding the cross-excitation of other modes during the preparation. Such a calibration bounds amplitudes. By itself it does not certify port independence, passivity on untested sectors or the reset.

\paragraph{Hold-time spectroscopy.} In a bulk acoustic resonator every mode is reached through the same qubit, so there is no separate port. The hold time supplies the selectivity instead, because the phase that an excitation acquires during the hold identifies the mode that held it. Prepare the qubit in $(\ket g+\ket e)/\sqrt2$, apply the write pulse, hold for a time $t$ with the qubit detuned, apply the read pulse, and measure both quadratures of the returned qubit coherence $A(t)$, normalised to the contrast of preparation and readout alone at zero delay. This is the sequence used to measure phonon coherence times~\cite{Chu2017,Chu2018,vonLupke2022}, taken here at many short hold times. If the Bell sequence resets the qubit before the read pulse, as in Sec.~\ref{sec:devices}, the calibration does the same; the reset then belongs to the read, and the band is defined just before it. In the single-excitation sector of Eq.~\eqref{eq:linear},
\begin{equation}
A(t)=\sum_j c_j\,f_j(t)\,e^{-i\omega_jt},\qquad c_j=u_{Qj}\,u'_{jQ},
\label{eq:holdtime}
\end{equation}
with one line for each mode $j$ of the device during the hold, the detuned qubit included. Here $u'_{jQ}$ is the amplitude that the write pulse transfers from the qubit to mode $j$, $u_{Qj}$ is the read coefficient of that mode, $\omega_j$ is its frequency during the hold, and $f_j$ is its decay envelope, with $f_j(0)=1$ and $|f_j|\le1$. A round trip through a spectator appears at the frequency of the spectator, which removes the circularity above.

A finite record cannot isolate one line, so the certificate is for a declared band $G$ of hold modes around the target. Demodulate the record at the target frequency and average it over hold times from $0$ to $T_w$ with normalised non-negative weights $W(t)$. The result is $Z=\sum_tW(t)A(t)e^{i\omega_Mt}=\sum_jc_jH_j$, where $H_j$ is the response of the window to line $j$, with $|H_j|\le1$. Let $r<1$ bound $|H_j|$ for every line outside the band, and let $T_G=\sum_{j\in G}|u_{Qj}|^2$ be the read transfer of the band. Passivity of the write and of the read, $\sum_j|u'_{jQ}|^2\le1$ and $\sum_j|u_{Qj}|^2\le1$, and the Cauchy--Schwarz inequality give $|Z|^2\le T_G+r^2(1-T_G)$, so that
\begin{equation}
T_G\ge\frac{a_L^2-r^2}{1-r^2},\qquad w^U=1-\frac{a_L^2-r^2}{1-r^2},
\label{eq:linebound}
\end{equation}
where $a_L\ge r$ is a lower confidence bound on $|Z|$. The number $r$ is not a property of the window alone. It must bound the response of the sampled record to every line that the device may have outside the band, with its envelope. For a $\sin^2$ window on uniformly spaced hold times we take the band as $\pm2/T_w$. For at least $200$ hold times, a line outside it and within the Nyquist interval of the sampling then has $|H_j|\le0.027$ if it is undamped or decays exponentially, and $|H_j|\le0.319$ for any real, non-negative and non-increasing envelope (Appendix~\ref{app:devices}). A line beyond the Nyquist interval responds as its alias. Lines for which no such bound is available, among them aliases that fall in or near the band, must be bounded separately: if their read transfers sum to at most $\epsilon_{\rm al}$, the bound on $T_G$ in Eq.~\eqref{eq:linebound} is lowered by $\epsilon_{\rm al}$. A longer window narrows the band and lowers $a_L$, because the envelopes decay over it. Every mode inside the band belongs to the claim, whether it is known or not. A claim for a single mode needs separate evidence that the band holds no other, and a long record is only a diagnostic for that (Appendix~\ref{app:devices}). The hold modes are those of the device with the qubit detuned, and the bare target differs from its hold mode by a weak admixture of the qubit.

The bound is the round-trip weight of the band. For matched write and read swaps dominated by the line at the demodulation frequency, without decay and without return from other lines, $|Z|\approx T_G$ and $1-|Z|^2\approx2(1-T_G)$ for $T_G$ near one. A weaker write, decay over the window, or several lines in the band whose amplitudes partly cancel in the window loosen the bound further (Appendix~\ref{app:devices}). The calibration and the test must use the same sequence, interleaved against drift.

Frequency noise makes the read coefficients fluctuate from shot to shot. Each realisation is a passive linear read and can be treated as a further classical branch, so the ceiling of Theorem~\ref{thm:qubitlossy} holds with the mean of $w$ over realisations, by the sum over branches given below that theorem. Equation~\eqref{eq:linebound} then bounds the mean of $T_G$ when $Z$ is the noise-averaged datum, provided the noise has the same statistics in the calibration and in the test. For noise that is constant during a shot, each realisation has sharp lines, the two inequalities above hold shot by shot, and Jensen's inequality gives the mean. Lines that the noise can move across the edge of the band then count as inside it. For white noise, whose increments during the write, the hold and the read are independent, the averaged record again has the form of Eq.~\eqref{eq:holdtime}, with mean coefficients and decaying envelopes. For orthogonal hold modes the same inequalities bound the band weight of the mean read amplitudes, which by Jensen's inequality is at most the mean of $T_G$; Appendix~\ref{app:devices} gives the condition that replaces them otherwise. In both cases $r$ refers to the lines as they appear in the record. The ceiling of Theorem~\ref{thm:cvlossy} is not concave in $w$: it is convex below $g^2$ and constant above, so substituting a mean is unsafe. For $g>0$ a mean $\bar u$ still gives the conservative ceiling $b_0+(b_a-b_0)\min\{\bar u/a,1\}$, where $b_u$ is the ceiling at transmissivity $u$ and $a=\min\{g^2,1\}$; at $g=0$ the ceiling is $1/(1+s)$ for every $u$. It requires a calibration on the excitation sectors that the squeezed probe populates, which a single-excitation calibration does not supply.

\paragraph{Resolved spectators.} When the target transfer is not known well enough, the identified spectators can be calibrated one by one. A spectator detuned by $\Delta$ from the target responds weakly to a smooth read pulse, but the first-order Fourier estimate of this suppression can be wrong by orders of magnitude, because during the swap the readout mode hybridises with the target and the spectator sees a smaller effective detuning. We therefore compute $|u_{QS}|$ by exact simulation of the mode spectrum and the actual pulse. This route certifies the target together with any unresolved modes, which must then be named in the claim. Modes within about one inverse pulse length of the target, such as two-level defects, cannot be resolved this way. If the classical state of the target can shift a spectator's frequency, for instance through a cross-Kerr term, the largest transfer over the allowed range of detunings must be used, because finite pulses have sidelobes.

\paragraph{Errors outside the calibrated sector.} Calibration probes a finite sector, typically the single-excitation sector of the two ports, so the remaining population needs its own allowance. Let $A$ be the physical read and $B$ the ideal passive read on the full space, under which the null input obeys Theorem~\ref{thm:qubitlossy}, and let $\epsilon_{\rm sec}$ bound their distance on the calibrated sector with any reference attached, $\tfrac12\|(A-B)\circ\iota_{\rm sec}\|_\diamond\le\epsilon_{\rm sec}$, where $\iota_{\rm sec}$ embeds the sector into the full input space. Equivalently, the output trace distance is bounded on in-sector inputs that span both ports and are prepared jointly with any reference, including the retained one. A direct bound on $A-B$ also suffices if it covers every normalised in-sector projection $\Pi\rho\Pi/\tr(\Pi\rho)$ of an admissible full input $\rho$, where $\Pi$ projects onto the sector, including its correlations with the retained reference. These projections need not obey the null, because a joint cutoff can itself entangle the ports (Appendix~\ref{app:devices}).

Informationally complete process tomography on the sector, with confidence bounds, establishes this norm without attaching a reference in every calibration run~\cite{ChuangNielsen1997}. The largest output error seen on individual bare probes does not. For a qubit, for example, the identity and replacement by the maximally mixed state differ by at most $1/2$ on bare inputs but by $3/4$ on half of a Bell pair.

Let $p$ be the out-of-sector probability. If the input, including the reference, is block diagonal across the sector boundary, or a classical flag resolves the mixture, the leakage is incoherent and the allowance is $\epsilon_{\rm tail}=p+(1-p)\epsilon_{\rm sec}$. For coherent leakage, the gentle-measurement lemma applied to each side of the comparison gives $\epsilon_{\rm tail}=2\sqrt p+\epsilon_{\rm sec}$. A single allowance $\sqrt p$ on the ceiling $(1+w)/2$ is not justified, because projecting both ports onto a common excitation cutoff can entangle them across the cut $RS\!:\!E$ that Theorem~\ref{thm:qubitlossy} needs. For the cutoff $N_S+N_E\le1$ the projected inputs have a ceiling of their own. By Lemma~\ref{lem:projected} of Appendix~\ref{app:devices}, the Bell fidelity of the ideal read on a normalised projection of a null input is at most
\begin{equation}
C_\Pi(u)=\begin{cases}\tfrac12+\tfrac14\sqrt{u/(1-u)},&0\le u\le\tfrac12,\\[2pt](1+u)/2,&\tfrac12\le u\le1,\end{cases}
\label{eq:projected}
\end{equation}
and this value is attained. At $u=1/4$ it is $\tfrac12+1/(4\sqrt3)\approx0.64$, above $5/8$. Comparing the physical input with its projection once then gives the ceiling $C_\Pi(w)+\sqrt p+\epsilon_{\rm sec}$, and the test may use the smaller of the two ceilings. When only the mean transmissivity is bounded, $C_\Pi$ is replaced by its concave majorant (Appendix~\ref{app:devices}).

Table~\ref{tab:calibration} collects the measurements. Three error terms enter the final comparison, and we keep their symbols apart: $\epsilon_{\rm read}$ for the distance of the actual read from the calibrated model, $\epsilon_{\rm reset}$ for the reset of Sec.~\ref{sec:reset}, and $\epsilon_{\rm tail}$ for the population outside the calibrated sector. Since $\epsilon_{\rm tail}$ contains $\epsilon_{\rm sec}$, the in-sector error is not counted again in $\epsilon_{\rm read}$.

\begin{table}[t]
\centering
\small
\begin{tabular}{@{}p{0.47\columnwidth}p{0.45\columnwidth}@{}}
\toprule
Measurement & What it bounds \\
\midrule
Phase-covariant, linear response of the readout & Validity of Eq.~\eqref{eq:linear} on the tested sector\\
Selective loading of the target, actual read pulse & Target transfer $T_M^L$, hence $w^U$ by Eq.~\eqref{eq:unitarity}\\
Hold-time spectroscopy of the write--read sequence & Lower bound on the read transfer $T_G$ of a declared band around the target, Eq.~\eqref{eq:linebound}\\
Selective loading of each accessible spectator & Direct check of $|u_{QS}|$\\
Mode spectroscopy & Detunings and couplings of resolved spectators\\
Cavity ringdown at $t_A$ & Bypass through the cavity\\
Transfer versus target occupation & Largest transfer over cross-Kerr shifts\\
Loading spectators on the preceding run & Memory between runs\\
Reset with loaded target and loaded spectators & Constrains selected reset responses; a bound on $\epsilon_{\rm reset}$ needs a characterisation of the allowed process\\
Process tomography on the sector: two-port preparations $(\ket{1,0}+e^{i\varphi}\ket{0,1})/\sqrt2$, $\varphi=0,\pi/2$, and vacuum--one-photon coherences & In-sector channel error $\epsilon_{\rm sec}$ as a diamond-norm distance, including coherences between the ports and correlations with the retained reference\\
Out-of-sector probability $p$, sector definition and calibration scope & Tail allowance $p+(1-p)\epsilon_{\rm sec}$ for flagged or block-diagonal leakage; $2\sqrt p+\epsilon_{\rm sec}$ for coherent leakage, or $\sqrt p+\epsilon_{\rm sec}$ with the ceiling of Eq.~\eqref{eq:projected}\\
\bottomrule
\end{tabular}
\caption{Calibration measurements and the quantity each one bounds. Every bound must hold across the allowed classical settings of the target and the history of earlier runs.}
\label{tab:calibration}
\end{table}

\section{Device forecasts}
\label{sec:devices}

We now ask whether an existing device could pass the test. The numbers in this section are forecasts of a simple model fed with published parameters, conditional on the calibrations of Sec.~\ref{sec:calibration}. Appendix~\ref{app:devices} gives the model.

\paragraph{A bulk acoustic resonator.} Bulk acoustic resonators coupled to a superconducting qubit are the natural test of attribution, because they host many modes close together. We model the device of von L\"upke \emph{et al.}~\cite{vonLupke2022}. We use its measured qubit--phonon coupling of $2\pi\times259.5$~kHz, the $12$~MHz spacing of its longitudinal modes, its transverse mode $1.1$~MHz from the target with a coupling of $2\pi\times91.3$~kHz, and the measured lifetimes and Ramsey times of the target mode, $T_1=81~\mu$s and $T_2^*=138~\mu$s, and of the qubit, $T_1=10.2~\mu$s and $T_2^*=10.5~\mu$s. Three choices are ours. The acoustic neighbours decay as the target does, the qubit rates measured at its rest detuning also hold during the resonant swaps, and the two longitudinal neighbours have the coupling of the target. We follow all five modes through a write swap, a hold with the qubit at its rest detuning, a reset of the qubit and a read swap, with decay and dephasing in every stage. The Bell signal, the calibration and the control of Fig.~\ref{fig:criterion} use this one sequence (Appendix~\ref{app:devices}).

With square pulses of $0.96~\mu$s the model gives a target transfer $|u_{QM}|^2\approx0.93$. The resolved spectators, dominated by the transverse mode, carry $w=8.1\times10^{-3}$, whereas counting every path other than the target through Eq.~\eqref{eq:unitarity} gives $w\approx0.06$. After a $2~\mu$s hold the Bell fidelity is $F_e\approx0.89$, well above the ceiling of about $0.53$ from Theorem~\ref{thm:qubitlossy}. The general bound would give ceilings of about $0.56$ with Eq.~\eqref{eq:deltaw} and $0.75$ with the moment cutoff of Proposition~\ref{prop:linear}, evaluated for one excitation and a thermal population of mean $0.02$ (Appendix~\ref{app:linear}). At this hold the general bound would therefore also suffice. The sharp ceiling matters where the margin is small. It extends the hold limit computed below from $78.2$ to $89.3~\mu$s, and for heterodyne readout the general bound fails above $w\approx0.04$--$0.08$, whereas the sharp ceiling certifies for every $w<\eta-n_{\rm add}$ (Fig.~\ref{fig:sharp}).

\paragraph{Leakage.} The forecast must also pay for population outside the modelled single-excitation sector, with the allowance $\epsilon_{\rm tail}$ of Sec.~\ref{sec:calibration}. We take $p=0.02$ as an assumed bound on the total out-of-sector population across the device and every allowed write branch. Separately, we assume $2\%$ residual excitation of the qubit, guided by the approximately $2\%$ measured after active cooling in an earlier device~\cite{Chu2018}, and we model its effect as a preparation efficiency of $0.98$. With $\epsilon_{\rm sec}=0$, the net margin at $2~\mu$s is $0.34$ for flagged or block-diagonal leakage. For coherent leakage it is $0.08$ with the allowance $2\sqrt p$ and $0.19$ with the projected ceiling of Eq.~\eqref{eq:projected}. More generally, let $m$ be the margin left after $\epsilon_{\rm sec}$ and every other allowance. With the first criterion, coherent leakage leaves a positive margin whenever $2\sqrt p<m$, that is, $p<m^2/4$, which is $3.28\%$ for the nominal margin at $2~\mu$s. With the second the condition is $\sqrt p<F_e-C_\Pi(w)$, here $p<10.8\%$.

\begin{figure}[t]
\centering
\includegraphics[width=\columnwidth]{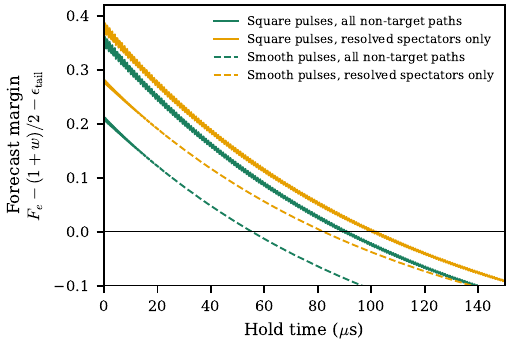}
\caption{Forecast net margin $F_e-(1+w)/2-\epsilon_{\rm tail}$ for the bulk acoustic device of Ref.~\cite{vonLupke2022}, against hold time, with an assumed out-of-sector probability $p=0.02$ charged as $\epsilon_{\rm tail}=p$, which assumes flagged or block-diagonal leakage and $\epsilon_{\rm sec}=0$ (Sec.~\ref{sec:calibration}). Solid: square pulses of $0.96~\mu$s for write and read. Dashed: equal-area $\sin^2$ pulses of $2.7~\mu$s for both swaps (the shortest such pulse with this peak coupling lasts $1.93~\mu$s). Green: $w$ counts every path other than the target, Eq.~\eqref{eq:unitarity}. Orange: $w$ counts the resolved spectators only. The width of the solid curves is a ripple at $1.1$~MHz (see text).}
\label{fig:regions}
\end{figure}

To see how long the target can hold the state and still be certified, in Fig.~\ref{fig:regions} we plot this net margin against the hold time. Amplitude that the write swap leaves in the transverse mode returns with a phase that turns at $1.1$~MHz. The margin therefore carries a ripple of about $\pm0.004$, and it changes sign a few times within about $2~\mu$s before it stays negative. We define the hold limit as the first hold time at which the margin is no longer positive. As the figure shows, with square pulses the limit is $89.3~\mu$s when every other path is counted, and $100.2~\mu$s for the resolved spectators alone. Varying the coupling, the lifetimes and the dephasing times over the corners of their reported uncertainties moves the all-paths limit between $87.3$ and $92.0~\mu$s (Appendix~\ref{app:devices}). This is a sensitivity range, not a confidence interval. For coherent leakage, $\epsilon_{\rm tail}=2\sqrt{0.02}\approx0.28$ moves the limit to $16.3~\mu$s, and the projected ceiling with the single allowance $\sqrt p$ moves it to $41.2~\mu$s. These limits use the exponential dephasing law of Appendix~\ref{app:devices}.

Smooth pulses suppress the transverse neighbour by more than an order of magnitude but last longer at the same peak coupling. The extra decay and dephasing of the qubit cost more than they save: with both swaps smooth the limits fall to $55.4$ and $82.1~\mu$s. The pulses should therefore be chosen for the net margin at the intended hold, not for the suppression.

\paragraph{Calibrated bound.} The numbers above take $w$ from the model. In an experiment $w$ would come from a calibration. We therefore simulate the hold-time protocol of Sec.~\ref{sec:calibration} with the same sequence and the same exponential dephasing as for the Bell signal, and a $\sin^2$ window of $4~\mu$s (Appendix~\ref{app:devices}). This window certifies the band within $0.5$~MHz of the target, which leaves the transverse mode outside. The windowed amplitude is $|Z|=0.883$, and Eq.~\eqref{eq:linebound} with $r=0.027$ gives $w^U=0.220$, against $0.073$ for the complement of the band transfer in the model. The ceiling $(1+w)/2$ rises from $0.53$ to $0.61$. The margin at $2~\mu$s becomes $0.26$ for flagged leakage and $0.11$ for coherent leakage with the projected ceiling, and the hold limits become $61.5$ and $22.8~\mu$s. These are forecasts for the mean record of the model, under its spectrum and its dephasing law. With $r=0.319$, which holds for any monotonically decaying line, $w^U=0.244$ and the limits are $57.9$ and $20.2~\mu$s. A narrower band costs transfer: a window of $16~\mu$s certifies $\pm125$~kHz with $w^U=0.285$ and limits of $52.3$ and $16.5~\mu$s (Table~\ref{tab:windows}). In every case $w^U$ lies above the complement of the band transfer.

The forecast depends most on the coherence of the qubit during the two swaps. Without pure dephasing of the qubit the limits would be $80.0$ and $35.7~\mu$s, and a positive margin for coherent leakage at a $2~\mu$s hold needs a qubit $T_2^*$ above $5.1~\mu$s, against the measured $10.5~\mu$s. If the dephasing follows the Gaussian law, in the calibration and in the signal, $w^U=0.152$ and the limits are about $80$ and $36~\mu$s, so a test needs the coherence of the qubit at short times, at the operating point of the swap, to be measured. With a residual excitation of the qubit of $5\%$ in place of the assumed $2\%$ the limits are $58.9$ and $20.9~\mu$s. With $10^6$ shots the statistical error of $|Z|$ is $0.8\times10^{-3}$. A one-sided allowance of $3.09$ standard deviations, which is a Gaussian approximation at significance $10^{-3}$, raises $w^U$ to $0.224$ and gives limits of $60.7$ and $22.8~\mu$s. The distribution-free allowance of Appendix~\ref{app:devices} gives $w^U=0.231$, and $59.7$ and $21.9~\mu$s.

These forecasts carry further caveats. The model is restricted to the single-excitation sector, with decay as imaginary energies and dephasing as white frequency noise. The all-paths margin rests on an independent measurement of the target transfer, which the experiment of Ref.~\cite{vonLupke2022} did not perform; the hold-time bound above is one way to obtain it, at the cost of a looser $w$. A real test also needs raw data with a trusted readout.

\paragraph{An electromechanical drum.} Reed \emph{et al.} converted propagating microwave qubits into the motion of a drum and reported an average transfer fidelity of $0.83$, with a $90\%$ confidence interval from $0.77$ to $0.86$~\cite{Reed2017}. Because the supplement accounts for populations outside the qubit code, $3F_{\rm avg}=2F_e+p_{\rm code}$ with $p_{\rm code}\le1$, so $F_e\ge0.745$ for the central estimate and $F_e\ge0.655$ for the lower end. Under the null model of Sec.~\ref{sec:sharp}, these values would certify the target if the spectator transmissivity were below $0.49$ and $0.31$, respectively, before any further margin. The reported capture and circuit losses do not calibrate a worst-case spectator channel, however, and the device has a single mechanical mode. We therefore present it as an illustration of the criterion on measured transfer data, not as a test of attribution.

\section{Limits and outlook}
\label{sec:outlook}

A violation of the thresholds shows that the declared target played a nonclassical role in retrieval at the declared time, relative to the calibrated alternatives. It does not show that the target alone held the state. That needs the reset test of Sec.~\ref{sec:reset}, with a reset error bounded as a channel distance. Attribution also applies only to the sampled times, and a claim for a whole interval requires additional dynamical assumptions.

The sharp thresholds assume a passive spectator path and, on each classical branch, an input that is separable between the reference and spectator on one side and the second port on the other. Within that model they hold for any port state. Joint quantum resources shared across this cut and a general decoder acting on higher output levels lie outside the model. For those, the general bound of Sec.~\ref{sec:general} remains, applied to unconditional scores, and postselected scores need its success-weighted form. The strongest calibration needs an independent measurement of the transfer from target to readout. Without it, the claim covers the target together with any modes that the calibration does not resolve, and with the hold-time bound of Sec.~\ref{sec:calibration} it covers the declared band.

The device results are forecasts, conditional on that calibration and on an assumed bound on the population outside the modelled sector. The constructor-theoretic version is exact only when the other paths carry no quantum information.

Within these limits, the method lets experimentalists say not only that their device stored a quantum state, but where. For multimode memories, the same test excludes crosstalk as a complete explanation of the data. The next experiment is a bulk acoustic device with a calibrated target transfer and a reset of its neighbouring modes whose channel error is measured. A lower bound on the fidelity recoverable from the target alone would then show that the target itself held the state. The same logic applies to tests of gravity-mediated entanglement~\cite{Bose2017,MarlettoVedral2017PRL}, with gravity as the target and residual couplings as the other paths. There the couplings must be bounded interval by interval, because local operations between intervals can cancel the net entangling phase while the couplings still entangle. We treat that case elsewhere.

\section*{Author contributions}
S.A.\ is the sole author. Large language models assisted with literature searches, language editing, and code for numerical verification. S.A.\ takes full responsibility for the analysis, conclusions, and final manuscript.

\section*{Code availability}
The code used to generate the figures and perform the numerical checks, including the optimisation seeds and truncation cutoffs, is openly available on Zenodo at \url{https://doi.org/10.5281/zenodo.24832540}.

\bibliographystyle{quantum}
\bibliography{references}

\appendix
\onecolumn

\section{Heterodyne ceilings}
\label{app:cv}

We use quadratures $x=(a+a^\dagger)/\sqrt2$, with vacuum variance $1/2$, and the coherent-state measure $d^2\alpha/\pi$. The heterodyne outcomes are sampled from the Husimi function, so the score of Eq.~\eqref{eq:score} corresponds to the operator
\begin{equation}
O_{g,s}=\int\frac{d^2\alpha\,d^2\beta}{\pi^2}\,e^{-s|\beta-g\alpha^*|^2}\,\proj{\alpha}\otimes\proj{\beta},\qquad 0\le O_{g,s}\le\one .
\end{equation}

\paragraph{Proof of Theorem~\ref{thm:cv}.} \emph{Step 1.} The partial transpose on $Q$ maps $\proj\beta$ to $\proj{\beta^*}$. Writing $\gamma=\beta^*$, we have $|\beta-g\alpha^*|=|\gamma-g\alpha|$, so
\begin{equation}
O^{T_Q}_{g,s}=\int\frac{d^2\alpha\,d^2\gamma}{\pi^2}\,e^{-s|\gamma-g\alpha|^2}\,\proj{\alpha}\otimes\proj{\gamma}.
\end{equation}
\emph{Step 2.} A passive two-mode rotation $U$ maps $\ket\alpha\ket\gamma$ to $\ket c\ket d$ with $c=(\gamma-g\alpha)/\sqrt{1+g^2}$ and $d=(\alpha+g\gamma)/\sqrt{1+g^2}$, with unit Jacobian. Hence $O^{T_Q}_{g,s}=U^\dagger(A_t\otimes\one)U$ with $t=s(1+g^2)$ and
\begin{equation}
A_t=\int\frac{d^2c}{\pi}\,e^{-t|c|^2}\proj c=\sum_{n\ge0}\frac{1}{(1+t)^{n+1}}\proj n ,
\label{eq:At}
\end{equation}
where angular integration makes the operator diagonal. \emph{Step 3.} For a state with positive partial transpose, $S=\tr[O^{T_Q}\rho^{T_Q}]\le\lambda_{\max}(A_t)=1/(1+t)=b_{g,s}$. The two-mode vacuum gives $\mathbb E|\beta-g\alpha^*|^2=1+g^2$ and attains the bound.

\paragraph{Gaussian evaluation.} For a zero-mean Gaussian state, let $\Sigma$ be the covariance matrix of the real and imaginary parts of the mismatch $\beta-g\alpha^*$. Then $S=\det(\one+2s\Sigma)^{-1/2}$. In the isotropic, phase-aligned standard form with local variances $V_R$, $V_Q$, correlations $\langle x_Rx_Q\rangle=c$, $\langle p_Rp_Q\rangle=-c$ and no mixed $x$--$p$ covariances, this becomes
\begin{equation}
S=\frac{1}{1+sA(g)},\qquad A(g)=V_Q+\tfrac12+g^2\big(V_R+\tfrac12\big)-2gc ,
\end{equation}
where $A$ is the mean squared mismatch. For a ceiling of the form $1/(1+sB)$, the margin is positive for every $s>0$ exactly when $A<B$, and it is then largest at $s=(AB)^{-1/2}$, where it equals $(\sqrt B-\sqrt A)/(\sqrt B+\sqrt A)$. When $A\ge B$ the margin is never positive.

\paragraph{Completeness.} For a two-mode squeezed vacuum with $N>0$ photons per arm sent through an attenuator with transmissivity $\eta\le1$ and added output noise $n_{\rm add}$ (for a thermal environment of occupation $n_B$, $n_{\rm add}=(1-\eta)n_B$), we have $V_R=N+\tfrac12$, $V_Q=\eta N+\tfrac12+n_{\rm add}$ and $c=\sqrt{\eta N(N+1)}$. Then
\begin{equation}
A(g)-(1+g^2)=N\Big(g-\sqrt{\eta(N+1)/N}\Big)^2+n_{\rm add}-\eta ,
\end{equation}
whose minimum over $g$ is $n_{\rm add}-\eta$. A positive margin against $b_{g,s}$ exists if and only if $n_{\rm add}<\eta$.

\paragraph{A two-mode Gaussian kernel.} For $t>0$ and $h\ge0$ let
\begin{equation}
O_{h,t}=\int\frac{d^2\alpha\,d^2\zeta}{\pi^2}\,e^{-t|\zeta-h\alpha^*|^2}\,\proj{\alpha}\otimes\proj{\zeta}.
\end{equation}
\begin{lemma}
\label{lem:twomode}
$\|O_{h,t}\|=1/[1+t\max(1,h^2)]$. For $0<h\neq1$ the norm is attained by a two-mode squeezed state with parameter $\min(h,1/h)$; at $h=0$ the vacuum suffices, and at $h=1$ it is approached as the squeezing diverges.
\end{lemma}
\begin{proof}
Condition on $\alpha$. As a function of $\zeta$, the kernel is a displaced copy of the one-mode operator $A_t$ of Eq.~\eqref{eq:At}, whose largest eigenvalue is $1/(1+t)$; hence $\|O_{h,t}\|\le1/(1+t)$. Conditioning instead on $\zeta$ and writing $|\zeta-h\alpha^*|^2=h^2|\alpha^*-\zeta/h|^2$ gives $\|O_{h,t}\|\le1/(1+th^2)$ for $h>0$. For attainability, a two-mode squeezed state with parameter $\lambda$ has $N=\lambda^2/(1-\lambda^2)$ photons per mode and, in the Gaussian evaluation above, mean squared mismatch $(N+1)(1+h^2)-2h\sqrt{N(N+1)}$. For $\lambda=h<1$ this equals $1$, and for $\lambda=1/h<1$ it equals $h^2$.
\end{proof}

\paragraph{Proof of Theorem~\ref{thm:cvlossy}.} By convexity, refine each branch into product components and fix one, with transmissivity $u<1$ and state $\rho_{RS}\otimes\sigma_E$, where $E$ is the second input port, and absorb the branch's phase rotation into the convention for the input. A passive beam splitter maps product coherent states to product coherent states, so the joint statistics of the reference outcome $\alpha$ and the readout $\beta$ equal those obtained by heterodyning $R$, $S$ and $E$, with outcomes $\alpha$, $z$ and $y$, and forming $\beta=\sqrt u\,z+\sqrt{1-u}\,y$. Two bounds follow.

\emph{First bound.} Conditional on $z$, the state of $R$ and $E$ is a product. Absorb the known shift $\sqrt u\,z$, and any record-dependent output displacement, into a displacement of $E$. The score becomes $\exp[-s(1-u)|y'-g'\alpha^*|^2]$ with $g'=g/\sqrt{1-u}$, and the separable ceiling of Theorem~\ref{thm:cv} gives at most $1/[1+s(1-u)(1+g'^2)]=1/[1+s(1-u+g^2)]$. Averaging over $z$ keeps this bound.

\emph{Second bound.} For every joint state, conditional on $\alpha$, the score is a displaced copy of $A_s$ acting on $Q$, so $\mathbb E[X]\le1/(1+s)$.

The smaller of the two is $1/(1+s)$ when $g^2\le u$ and $1/[1+s(1+g^2-u)]$ when $g^2>u$, that is, $b_u(g,s)$. It increases with $u$, so averaging over branches with $u\le w$ gives $b_w$. At $u=1$, Lemma~\ref{lem:twomode} applies directly with $h=g$ and $t=s$. With a vacuum port, heterodyning $E$ gives a unit-variance complex Gaussian $y$; averaging over it reduces the score to $C^{-1}e^{-r|z-h\alpha^*|^2}$ with $C=1+s(1-u)$, $h=g/\sqrt u$ and $r=su/C$, and Lemma~\ref{lem:twomode} shows that a two-mode squeezed state of $R$ and $S$ attains $b_u$, in the limit of infinite squeezing when $g^2=u>0$. At $u=0$ the separable bound applies directly, even with a classically chosen output displacement.

If each calibrated conditional read lies within half-diamond distance $\epsilon_{\rm read}$ of this model on the admissible inputs, the ceiling becomes $b_{w^U}+\epsilon_{\rm read}$, where $w^U$ is an upper confidence bound from independent calibration.

\paragraph{Proof of Proposition~\ref{prop:converse}(i).} When $g^2\le w$, the ceiling is $1/(1+s)$, and $A(g)=1+n_{\rm add}+(\sqrt{N+1}\,g-\sqrt{\eta N})^2\ge1$ already prevents a violation. When $g^2>w$, $B=1+g^2-w$ and
\begin{equation}
A(g)-B=N\big(g-\sqrt{\eta(N+1)/N}\big)^2+n_{\rm add}-\eta+w .
\end{equation}
If $\eta-n_{\rm add}>w$, then $\eta>w$, the minimising gain satisfies $g^2=\eta(N+1)/N>w$, and $A<B$ there. Otherwise $A\ge B$ for every $g$. Figure~\ref{fig:sharp} optimises $g$ and $s$ numerically; at $\eta=0.6$, $n_{\rm add}=0.1$ and $N=0.5$ the margins at $w=0$, $0.10$, $0.25$ and $0.49$ are $0.0629$, $0.0495$, $0.0299$ and $0.0011$.

\paragraph{Passive-write simulator for Proposition~\ref{prop:converse}(ii).} For $0<w<\eta\le1$, split the signal $a$ with a vacuum mode $v$. Store $c=\sqrt T\,a+\sqrt{1-T}\,v$ in the spectator and heterodyne $d=\sqrt{1-T}\,a-\sqrt T\,v$; the outcome has the commuting dilation $m=d+z^\dagger$ with an independent vacuum $z$. At read, $c$ passes the spectator path with vacuum $e$ and the output is displaced by $km$:
\begin{equation}
q=\big(\sqrt{wT}+k\sqrt{1-T}\big)a+\big(\sqrt{w(1-T)}-k\sqrt T\big)v+\sqrt{1-w}\,e+kz^\dagger .
\end{equation}
With $T=w/\eta$ and $k=\sqrt{\eta-w}$ the coefficient of $v$ vanishes and $q=\sqrt\eta\,a+\sqrt{1-w}\,e+\sqrt{\eta-w}\,z^\dagger$, a phase-insensitive channel with transmissivity $\eta$ and added noise $\eta-w$; the identity holds for every input, including inputs entangled with a reference. For the thermal marginal of the two-mode squeezed source, the state of $c$ given $m$ is displaced thermal with residual occupation $TN/[1+(1-T)N]$; subtracting the known amplitude at write time and restoring it at read time leaves this occupation, $0.20$ in the example of Sec.~\ref{sec:sharp}, on every outcome.

\section{Qubit threshold}
\label{app:qubit}

We take $a_Q=\sqrt u\,a_S+\sqrt{1-u}\,a_E$ and $a_D=-\sqrt{1-u}\,a_S+\sqrt u\,a_E$ for the beam splitter $U_u$, retain $Q$ and discard $D$. The effect on $RQ$ is the projector onto $\ket{\Phi^+}$, extended by zero outside the code levels of $Q$, and every trial counts.

\paragraph{Reduction.} By convexity it suffices to take a pure product input $\ket\psi_{RS}\ket\phi_E$, with $\ket\psi=\sum_{r=0}^1\ket r\ket{\psi_r}$ and $\sum_r\|\psi_r\|^2=1$. Define $A_r=(\bra r_Q\otimes\one_D)U_u(\one_S\otimes\ket\phi_E)$. Then $F_e=\tfrac12\|A_0\psi_0+A_1\psi_1\|^2$. The row operator $[A_0\ A_1]$ and its adjoint have equal norm, so
\begin{equation}
\sup_\psi F_e=\tfrac12\sup_{\|d\|=1}\sum_{r}\|A_r^\dagger d\|^2=\sup_{\|d\|=1}\bra\phi\rho_E(d)\ket\phi,\qquad \rho_E(d)=\tr_S\big[U_u^\dagger(\tau_Q\otimes\proj d_D)U_u\big],
\end{equation}
with $\tau=(\proj0+\proj1)/2$. Here $d$ is a variational vector; the physical protocol discards $D$.

\paragraph{One relative mode.} Write $D_a(z)=\exp(za^\dagger-\bar za)$ and $\chi_\omega(z)=\tr[\omega D_a(z)]$. The reverse beam splitter gives $\chi_{\rho_E(d)}(z)=\chi_\tau(\sqrt{1-u}\,z)\,\chi_d(\sqrt u\,z)$, and the Weyl--Parseval identity gives
\begin{equation}
\bra\phi\rho_E(d)\ket\phi=\int_{\mathbb C}\frac{d^2z}{\pi}\,\chi_\tau(\sqrt{1-u}\,z)\,\chi_d(\sqrt u\,z)\,\chi_\phi(-z),\qquad \chi_\tau(y)=e^{-|y|^2/2}\big(1-|y|^2/2\big).
\end{equation}
On two auxiliary modes carrying the product vector $\ket{d,\phi}$, put $b=(\sqrt u\,a_D-a_E)/\sqrt{1+u}$, so that $[b,b^\dagger]=1$ and $D_{a_D}(\sqrt u\,z)D_{a_E}(-z)=D_b(\sqrt{1+u}\,z)$. The overlap is then the quadratic form, on the product vector $\ket{d,\phi}$, of
\begin{equation}
H_u=\int_{\mathbb C}\frac{d^2z}{\pi}\,e^{-(1-u)|z|^2/2}\Big(1-\tfrac{1-u}{2}|z|^2\Big)D_b(\sqrt{1+u}\,z),
\end{equation}
tensored with the identity on the orthogonal mode. For $0<u<1$ the weight is integrable, so $H_u$ is bounded, and rotation invariance makes it diagonal in the number basis of $b$. With $x=|z|^2$ and $\bra nD(y)\ket n=e^{-|y|^2/2}L_n(|y|^2)$, its eigenvalues are
\begin{equation}
h_n=\int_0^\infty e^{-x}\Big(1-\tfrac{1-u}{2}x\Big)L_n\big((1+u)x\big)\,dx .
\end{equation}
The Laguerre generating function gives
\begin{equation}
\sum_{n\ge0}h_nt^n=\frac{1}{1+ut}-\frac{(1-u)(1-t)}{2(1+ut)^2}=\frac{1+u}{2}\,\frac{1+t}{(1+ut)^2},
\end{equation}
so $h_0=(1+u)/2$ and, for $n\ge1$, $h_n=h_0[(-u)^n+n(1-u)(-u)^{n-1}]$. Hence $|h_n|/h_0\le u^n+n(1-u)u^{n-1}\le1$, the last step using the first two terms of $(u+1-u)^n$. Thus $H_u\le h_0\one$, which bounds every test vector $d$ and every port state $\phi$. At $u=0$ the output is the port and is separable from $R$; at $u=1$ the ceiling is one. Convexity and trace-norm closure extend the bound to mixed and separable inputs, and monotonicity in $u$ to mixtures of branches.

\paragraph{Corrections and attainment.} Since $\langle\Phi^+|(\one\otimes V)\rho(\one\otimes V^\dagger)|\Phi^+\rangle=\langle\Phi_V|\rho|\Phi_V\rangle$ with $\ket{\Phi_V}=(\bar V\otimes\one)\ket{\Phi^+}$ for a code-preserving unitary $V$, where $\bar V$ is the complex conjugate, a final correction rotates only the reference. A known displacement directly after the splitter can be moved to the unrestricted spectator input for $u>0$. With a vacuum port, the input $(\ket{00}+\sqrt u\ket{11})/\sqrt{1+u}$ gives $F_e=(1+u)/2$. With a fixed Bell source, the write instrument with Kraus operators $B/\sqrt{1+u}$ and $BX/\sqrt{1+u}$, $B={\rm diag}(1,\sqrt u)$, followed by an $X$ correction of the output on the second outcome, attains the same value and keeps the reference marginal maximally mixed. A general recovery from higher output levels, or conditioning on successful trials, defines a different test.

\paragraph{Vacuum-port check.} With a vacuum port the dual of pure loss maps the Bell projector to $\sum_{\ell\ge0}\proj{v_\ell}$ with orthogonal vectors $\ket{v_\ell}=\sqrt{(1-u)^\ell/2}\,\big(\ket{0,\ell}+\sqrt{(\ell+1)u}\,\ket{1,\ell+1}\big)$, whose squared norms $\tfrac12(1-u)^\ell[1+(\ell+1)u]$ decrease with $\ell$; the largest is $(1+u)/2$, as above.

\paragraph{Numerical cross-checks.} We built the operator whose quadratic form on product vectors $\ket{d,\phi}$ is $\bra\phi\rho_E(d)\ket\phi$ from exponentiated beam-splitter generators, restricted it to complete number sectors with up to six excitations, and found its spectrum equal to $\{h_n\}$ at $u=0.1$, $0.25$, $0.6$ and $0.9$; it agreed with direct forward evaluation to $10^{-16}$. Alternating searches over spectator and port states, seeded with squeezed, cat and random states, found no value above $(1+u)/2$. A nonlinear qubit coupler outside its calibrated sector still needs the tail allowance of Sec.~\ref{sec:calibration}.

\section{Proofs for Sec.~\ref{sec:readers}}
\label{app:readers}

\begin{lemma}
\label{lem:norm}
Let $\Pi_i=\proj\Psi_{RQ_i}\otimes\one$ for $i=1,\dots,k$. Then $\|\tfrac1k\sum_i\Pi_i\|\le p_{\max}+(1-p_{\max})/k$.
\end{lemma}

\begin{proof}
First, $\|\Pi_i\Pi_j\|=p_{\max}$ for $i\neq j$: a direct computation gives $\Pi_i\Pi_j\Pi_i=\proj\Psi_{RQ_i}\otimes\sum_np_n^2\proj n_{Q_j}$, whose norm is $p_{\max}^2$. Write $c=p_{\max}$. For a unit vector $v$, let $w_i=\Pi_iv$ and $X=\sum_i\|w_i\|^2=\bra v\sum_i\Pi_i\ket v$. Then $X=\langle v,\sum_iw_i\rangle\le\|\sum_iw_i\|$, and
\begin{equation}
\Big\|\sum_iw_i\Big\|^2=X+\sum_{i\neq j}\langle w_i,\Pi_i\Pi_jw_j\rangle\le X+c\Big(\sum_i\|w_i\|\Big)^2-cX\le X(1-c+ck),
\end{equation}
using the Cauchy--Schwarz inequality in the last step. Hence $X\le1-c+ck$.
\end{proof}

\emph{Proof of Theorem~\ref{thm:readers}.} If $\rho_{RQ_1\dots Q_k}$ is a symmetric extension, then $\bra\Psi\rho_{RQ}\ket\Psi=\tr[\rho_{RQ_1\dots Q_k}\tfrac1k\sum_i\Pi_i]$, and Lemma~\ref{lem:norm} applies.

\emph{Tightness.} Let $m$ maximise $p_m$ and set $v_i=\ket\Psi_{RQ_i}\otimes_{j\ne i}\ket m_{Q_j}$. Direct contraction gives $\Pi_iv_i=v_i$ and $\Pi_iv_j=p_m v_i$ for $j\neq i$. Hence $v=\sum_iv_i$ satisfies $\tfrac1k\sum_i\Pi_iv=[p_{\max}+(1-p_{\max})/k]\,v$. The normalised state $\ket v$ is symmetric under permutations of the readers, and its marginal on $RQ_1$ attains Eq.~\eqref{eq:kreaders}. For $p_{\max}=0.7$ and $k=3$ it gives $0.8$.

\emph{Fixed reference marginal.} Write $\ket\Psi=(\sqrt{\rho_R}\otimes\one)\ket\Omega$ with $\ket\Omega=\sum_n\ket{n,n}$. For a product state, $\bra\Psi\sigma\otimes\tau\ket\Psi=\tr[\sqrt{\rho_R}\sigma\sqrt{\rho_R}\tau^T]\le\tr[\rho_R\sigma]$. Averaging over a separable decomposition whose reference marginal is $\rho_R$ gives $\tr\rho_R^2$, which equals $(1-\lambda^2)/(1+\lambda^2)$ for a two-mode squeezed target. The classically correlated mixture $\sum_np_n\proj{nn}$ attains it. At finite $k$, Eq.~\eqref{eq:kreaders} remains an upper bound under a fixed marginal but is in general not attained with it. For two readers and Schmidt weights $(0.7,0.3)$ the state attaining $0.85$ is unique and has reference marginal $(14/17,3/17)$. With the reference marginal fixed to that of the source, $(0.7,0.3)$, the largest overlap is $(0.7+0.3/\sqrt2)^2\approx0.832$. It is the square of the optimal unilocal broadcasting fidelity of Ref.~\cite{Xie2017}, because every state with this marginal arises from $\ket\Psi$ by a channel on its second system; a semidefinite program gives the same value.

\emph{Gaussian channels.} A thermal attenuator with transmissivity $\eta$ and added noise $n_{\rm add}$ admits a $k$-reader extension when $n_{\rm add}\ge\max(0,\eta-1/k)$. For $\eta\le1/k$, attenuate by $k\eta$ and split into $k$ balanced outputs, adding any required excess Gaussian noise to the outputs. Otherwise, an amplifier of gain $G=k\eta$, with minimal added noise $G-1$, followed by the splitter gives each output transmissivity $\eta$ and added noise $(G-1)/k=\eta-1/k$. The converse follows from the characterisation of Gaussian extendibility in Ref.~\cite{Lami2019}.

\section{Moment-bounded distances}
\label{app:linear}

\begin{proposition}
\label{prop:linear}
For a passive linear readout, if every admissible input satisfies $\langle\hat n^2\rangle\le K$, where $\hat n$ is the total number of excitations in the readout path and the effective spectator mode, then
\begin{equation}
\delta\le\min\big(1,\theta\sqrt K\big),\qquad \sin\theta=\sqrt w .
\label{eq:secondmoment}
\end{equation}
\end{proposition}

\begin{proof}
Removing $e$ from the readout path, i.e.\ setting $\theta=0$, gives a channel that ignores $\Ebar$ and is therefore entanglement breaking. The difference between the two channels is a beam splitter $U_\theta=e^{-i\theta G}$ between $e$ and the readout path. The generator conserves $\hat n$, and on the sector with $n$ excitations $\|G_n\|=n$, so $\|U_{\theta,n}-\one\|\le n\theta$. For a state $\psi=\sum_n\psi_n$,
\begin{equation}
\|(U_\theta-\one)\psi\|^2=\sum_n\|(U_{\theta,n}-\one)\psi_n\|^2\le\theta^2\langle\hat n^2\rangle .
\end{equation}
For pure states the trace distance is at most this norm; mixed states follow by purification. A classical target contributes displacements of the output, which are unitary and preserve the set of entanglement-breaking channels, so the bound does not depend on $t$.
\end{proof}

\emph{Mean-energy version.} On each sector, an eigenphase $x$ of $U_{\theta,n}$ satisfies $|x|\le n\theta$, and $|e^{ix}-1|^2=2(1-\cos x)\le2|x|$. Hence $\|(U_\theta-\one)\psi\|^2\le2\theta\langle\hat n\rangle$ for any purification, and a uniform conditional mean bound $\langle\hat n\rangle\le\bar n$ gives $\delta\le\min(1,\sqrt{2\theta\bar n})$, including all reference correlations. A mean averaged across an unrestricted classical record does not supply this uniform bound: a mixture of vacuum and $\ket L$ with weight $\bar n/L$ on the latter has $\langle\hat n\rangle=\bar n$ but $\langle\hat n^2\rangle=\bar nL$, and if the classical flag identifies the high-$L$ component, its conditional mean is uncontrolled.

\emph{Reset with a mean-energy bound.} For pure loss $\mathcal L_u$ with survival $0<u<1$ and replacement by vacuum $\mathcal L_0$, choose isometric dilations with $V_0^\dagger V_u=(1-u)^{\hat n/2}$. For any purification of the input, the two joint outputs have overlap $\tr[\rho_S(1-u)^{\hat n/2}]$. The overlap depends only on the photon-number distribution of $\rho_S$. Since $k\mapsto q^k$ with $q=\sqrt{1-u}$ is convex and decreasing on the integers, its smallest mean over distributions with $\langle\hat n\rangle\le\bar n$ is the chord between the adjacent occupations $n=\lfloor\bar n\rfloor$ and $n+1$, namely $q^n(1-f+fq)$ with $f=\bar n-n$; Jensen's inequality gives the weaker $q^{\bar n}$. The pure-state trace distance is then at most $\sqrt{1-q^{2n}(1-f+fq)^2}$, and tracing out the environment does not increase it, which gives Eq.~\eqref{eq:dE}~\cite{Nair2018}. At $u=1/4$ and $\bar n=0.35$ the bound is $0.303$, against $0.310$ from Jensen's inequality, both rounded up.

For one excitation together with a geometric thermal population of mean $p$, $\langle\hat n^2\rangle=1+3p+2p^2$. The inset of Fig.~\ref{fig:sharp} uses Eq.~\eqref{eq:secondmoment} with independent thermal occupations $N$ and $p=0.02$, for which $\langle\hat n^2\rangle=2N^2+N+2p^2+p+2Np$; an adversarial conditional branch can have a different occupation distribution.

\emph{Pooled port data.} Take $u=1/5$, a spectator code spanned by $\ket0$ and $\ket2$, and the port state $\ket2$. The populated output levels are $0,\dots,4$, and the decoder with Kraus operators $\ket0\!\bra1-\ket1\!\bra3$, $\ket0\!\bra2+\ket1\!\bra4$ and $\ket1\!\bra0$ is trace preserving on them; higher levels can be sent to a fixed state. Half of a Bell pair encoded in this code gives the decoded Bell fidelity $\tfrac14\big[(\tfrac{2\sqrt2}{5}+\tfrac{6\sqrt6}{25})^2+(\tfrac45+\tfrac{4\sqrt6}{25})^2+(\tfrac{4\sqrt6}{25})^2\big]\approx0.73$, so this channel is at least $0.22>w$ from the entanglement-breaking set. Now draw $z$ with density $e^{-|z|^2}/\pi$ and displace the spectator by $-2z$ and the port by $z$. Since $-2\sqrt u+\sqrt{1-u}=0$, the displacements cancel in the retained output and only displace the discarded one, so the decoded fidelity is unchanged. The input is a classical mixture of products across $RS\!:\!E$. Pooled over $z$, however, the port state is $\int d^2\alpha\,Q_2(\alpha)\proj\alpha$ with $Q_2(\alpha)=e^{-|\alpha|^2}|\alpha|^4/(2\pi)$, a mixture of coherent states, whereas each preparation $D(z)\ket2$ has overlap below $0.39$ with any Gaussian state. The raw single-rail readout of Theorem~\ref{thm:qubitlossy} stays below $(1+u)/2=0.6$ throughout.

\section{Device models}
\label{app:devices}

\emph{Bulk acoustic resonator.} We work in the single-excitation subspace spanned by the qubit, the target phonon, a transverse mode at $+1.1$~MHz with relative coupling $91.3/259.5$, and the two longitudinal neighbours at $\pm12$~MHz with the coupling of the target, $g_0=2\pi\times0.2595$~MHz. Only the transverse mode whose coupling is reported in Ref.~\cite{vonLupke2022} is included. Qubit and phonon decay enter as imaginary energies $-i/(2T_1)$, which correctly describes survival amplitudes when lost population goes to vacuum. Dephasing follows an exponential law: each phonon mode and the qubit has pure dephasing at the rate $1/T_\phi$, with $1/T_\phi=1/T_2^*-1/(2T_1)$, as for white frequency noise. The coherence between the vacuum and the single-excitation subspace then evolves under the same generator with $-i/T_\phi$ added to each mode, and the populations follow from the corresponding master equation. The published phonon times, $81$ and $138~\mu$s, were measured with the qubit at its rest detuning, so they contain the decay of the hold mode through the qubit. We give all four phonon modes the bare times $T_1=86.0~\mu$s and $T_2^*=145.0~\mu$s, for which the population and the coherence of the target-like hold mode fall to $1/e$ after $81$ and $138~\mu$s.

The sequence is a write swap with qubit and target on resonance, a hold with the qubit at its rest detuning of $-4.1$~MHz, a reset of the qubit, which discards any excitation left on it so that the read mode starts in vacuum, and a read swap. A square pulse uses the full coupling for a time $\pi/(2g_0)\approx0.96~\mu$s; smooth pulses use a $\sin^2$ envelope with the same area and a peak no larger than $g_0$, so their duration is at least $\pi/g_0\approx1.93~\mu$s. Each noise realisation is a passive linear read, so the transmissivities are means over realisations: the read transfer $|u_{QM}|^2$, the resolved spectator transmissivity and $|u_{QQ}|^2$ are the populations that reach the qubit in the read swap, and the all-paths transmissivity follows from Eq.~\eqref{eq:unitarity}. For a hold time $t_h$, let $\eta$ be $0.98$ times the population returned to the read qubit and $\kappa=\sqrt{0.98}\,{\rm Re}[e^{i(\omega_Mt_h-\phi_0)}A(t_h)]$, where $A$ is the returned coherence of Eq.~\eqref{eq:holdtime}, $\omega_M$ the frequency of the target-like hold mode and $\phi_0$ the phase of the path through that mode; the factor $0.98$ accounts for an assumed residual excited population of the qubit of $2\%$. The Bell fidelity of the resulting channel is $F_e=(1+\eta+2\kappa)/4$. The sensitivity range of Sec.~\ref{sec:devices} evaluates the 32 corners of the reported spreads in coupling ($259.5\pm0.3$~kHz), qubit $T_1$ ($10.2\pm0.4~\mu$s) and $T_2^*$ ($10.5\pm0.5~\mu$s), and target-mode $T_1$ ($81\pm1.1~\mu$s) and $T_2^*$ ($138\pm2.5~\mu$s), with the pulse duration fixed and the bare phonon times matched again at each corner. The measured echo time of the qubit, $11.6~\mu$s, is only moderately longer than its Ramsey time of $10.5~\mu$s. We use the exponential law as the reference and, to assess the sensitivity to the decay at short times, a Gaussian law matched to the same hold-mode times: each phonon mode and the qubit has a frequency offset that is fixed through the write, the hold and the read of one trial, averaged over $4\times10^4$ draws with a fixed seed. The control in Fig.~\ref{fig:criterion} randomises the phase of the target mode in its number basis immediately before the read; for the hidden key, with its key in the target states $\ket\pm$, the same control gives $\mathcal D_Z$ and $F_e=1/2$. The tail allowance $\epsilon_{\rm tail}$ is subtracted separately from the margin and is distinct from the factor $0.98$.

\emph{Hold-time calibration.} We simulate the sequence of Sec.~\ref{sec:calibration} in the same model. It is the sequence of the Bell signal, with square swaps, the same dephasing and the reset of the qubit before the read. Under the exponential law the record $A(t)$ is the coherence between the vacuum and the single-excitation subspace, which we compute exactly, without noise draws. The datum is $|Z|$ with $Z=\sum_tW(t)A(t)e^{i\omega_Mt}$, where $W$ is a normalised $\sin^2$ window over hold times from $0$ to $T_w$ in steps of $10$~ns. Table~\ref{tab:windows} gives the result for six windows with $r=0.027$. The lines of the model outside the band respond with at most $0.021$, and with $0.004$ for the reference window. During the hold the transverse mode lies $1085$~kHz from the target, outside every band of the table. The shot noise quoted in Sec.~\ref{sec:devices} is for $400$ hold times, two quadratures and $1250$ shots each. The distribution-free allowance is Hoeffding's, applied to the quadrature along a phase that is fixed independently of the data: for outcomes $\pm1$ at unit contrast and $n$ shots per hold time, its radius at significance $\alpha$ is $[2\ln(1/\alpha)\sum_kW_k^2/n]^{1/2}$, here $0.0064$. For coherent leakage the table uses the smaller of the two ceilings of Sec.~\ref{sec:calibration}, with the concave majorant of $C_\Pi$ because the calibration bounds a mean.

\begin{table}[h!]
\centering
\small
\begin{tabular}{@{}rrccccc@{}}
\toprule
$T_w$ ($\mu$s) & Band (kHz) & $|Z|$ & $w^U$ & $1-\bar T_G$ & Flagged ($\mu$s) & Coherent ($\mu$s)\\
\midrule
$2$ & $\pm1000$ & $0.890$ & $0.208$ & $0.073$ & $63.4$ & $23.8$\\
$3$ & $\pm667$ & $0.887$ & $0.214$ & $0.073$ & $62.4$ & $23.7$\\
$4$ & $\pm500$ & $0.883$ & $0.220$ & $0.073$ & $61.5$ & $22.8$\\
$8$ & $\pm250$ & $0.871$ & $0.242$ & $0.073$ & $57.9$ & $20.9$\\
$16$ & $\pm125$ & $0.846$ & $0.285$ & $0.073$ & $52.3$ & $16.5$\\
$32$ & $\pm62.5$ & $0.799$ & $0.362$ & $0.073$ & $41.3$ & $9.1$\\
\bottomrule
\end{tabular}
\caption{Hold-time calibration for six windows under the exponential dephasing law. The band is two cycles per window on either side of the target, and $w^U$ follows from Eq.~\eqref{eq:linebound} with $r=0.027$. The column $1-\bar T_G$ is the complement of the mean read transfer of the band in the model, which $w^U$ must exceed. The last two columns are the forecast hold limits for flagged and for coherent leakage, with $p=0.02$ and $\epsilon_{\rm sec}=0$.}
\label{tab:windows}
\end{table}

\emph{Leakage of the window.} Let the hold times be $t_k=(k+\tfrac12)\Delta t$ for $k=0,\dots,N-1$, with $T_w=N\Delta t$ and $W_k=(2/N)\sin^2(\pi t_k/T_w)$, so that $\sum_kW_k=1$ and $W_k\le2/N$. A line offset by $\Delta f$ from the target, with envelope $f_k$, has the response $H=\sum_kW_kf_ke^{-2\pi i\Delta ft_k}$. Its modulus depends on $\Delta f$ only modulo $1/\Delta t$, so at the $10$~ns step an undamped line $100$~MHz from the target cannot be told from the target. Take a line within the Nyquist interval, $|\Delta f|\le1/(2\Delta t)$, and outside the band, so that $q=|\Delta f|T_w\ge2$. For an exponential envelope $e^{-at/T_w}$ with any $a\ge0$, the response of the continuous window is
\begin{equation}
I_a(q)=\frac{4\pi^2(1-e^{-s})}{s(s^2+4\pi^2)},\qquad s=a+2\pi iq.
\label{eq:expline}
\end{equation}
The factor $1-e^{-s}$ lies on the segment from $1$ to $1-e^{-2\pi iq}$, and $|s|$ and $|s\pm2\pi i|$ are smallest at $a=0$, so $|I_a(q)|\le\max\{1,2|\sin\pi q|\}/[2\pi q(q^2-1)]$. For $q\ge2$ this is at most $0.02671$, the first sidelobe of the window, reached at $q\approx2.36$. On the midpoint grid the response is $\sum_\ell(-1)^\ell I_a(q+\ell N)$, and for $q\le N/2$ the terms with $\ell\ne0$ add at most $32\zeta(3)/(\pi N^3)<2\times10^{-6}$ when $N\ge200$. Hence $|H|<0.027$ for every undamped or exponentially damped line. A Gaussian envelope, in contrast, can reach $0.052$. For any real envelope with $1\ge f_0\ge f_1\ge\dots\ge0$ a weaker bound holds. The modulus $|H|$ is convex in the envelope, so it is largest at an extreme point of this set, a step with $f_k=1$ for $k<m$ and $f_k=0$ otherwise. The sequence $a_k=W_kf_k$ is then unimodal with maximum at most $2/N$, so its total variation, counted from zero to zero, is at most $4/N$. Summation by parts gives $|\sum_ka_kz^k|\le\sum_k|a_k-a_{k-1}|/|1-z|$ for $z=e^{-2\pi i\Delta f\Delta t}$, hence
\begin{equation}
|H|\le\frac{2}{N\,|\sin(\pi\Delta f\Delta t)|}\le\frac{2}{N\sin(2\pi/N)},
\label{eq:monotone}
\end{equation}
which is below $0.319$ for $N\ge200$ and tends to $1/\pi$. The largest response of a step is about $0.212$, so the bound is safe but not tight.

Unequal loss and dephasing rates make the modes of the generator $B$ of the mean coherence during the hold slightly non-orthogonal, so we justify Eq.~\eqref{eq:linebound} by a condition that does not need them to be orthogonal. Write $A(t)=v^\dagger e^{Bt}x$ with the mean write vector $x$ and the mean read vector $v$, reset included, both of norm at most one. Let $K=\sum_tW(t)e^{i\omega_Mt}e^{Bt}$, so that $Z=v^\dagger Kx$, and let $G$ project onto the band of the lossless hold Hamiltonian. If $KK^\dagger\le G+r^2(\one-G)$, then $|Z|^2\le v^\dagger KK^\dagger v\le r^2+(1-r^2)\|Gv\|^2$, and $\|Gv\|^2\le\bar T_G$ by Jensen's inequality, which is Eq.~\eqref{eq:linebound} for the mean band transfer $\bar T_G$; an excess of at most $\delta\one$ replaces $a_L^2$ by $a_L^2-\delta$. In the model the largest eigenvalue of $KK^\dagger-G-r^2(\one-G)$ is negative for all six windows of Table~\ref{tab:windows} ($-7.2\times10^{-4}$ for the $4~\mu$s window). An experiment must justify the condition for the modes and settings that it admits.

A mode inside the band cannot be excluded by the bound. Take two degenerate, lossless modes with equal couplings to the qubit, which is decoupled during the hold. The qubit couples only to their symmetric superposition, so every write--read record is that of a single mode with a coupling larger by $\sqrt2$. A full swap then has unit band transfer, while an excitation in the bare target reaches the qubit with probability one half.

\emph{Projected inputs.} The cutoff $N_S+N_E\le1$ on the two input ports can entangle them: the product input $\ket{\Phi^+}_{RS}\ket+_E$ projects onto $(\ket{000}+\ket{001}+\ket{110})/\sqrt3$ in the order $R,S,E$, which has Schmidt rank two across $RS\!:\!E$. The original input obeys Theorem~\ref{thm:qubitlossy}; the projected state need not.

\begin{lemma}[Projected inputs]
\label{lem:projected}
Let $\Pi$ project the two input ports of a beam splitter of transmissivity $u$ onto $N_S+N_E\le1$ and leave the reference untouched. Over all normalised projections $\Pi\rho\Pi/\tr(\Pi\rho)$ of inputs $\rho$ that are separable across $RS\!:\!E$, the largest Bell fidelity of the ideal read with the fixed single-rail readout, including the corrections of Theorem~\ref{thm:qubitlossy}, is $C_\Pi(u)$ of Eq.~\eqref{eq:projected}.
\end{lemma}

\begin{proof}
A projected mixture is a mixture of projected pure product inputs, reweighted by their projection probabilities, so it suffices to take $\ket\psi_{RS}\ket\phi_E$. Only the vacuum and one-photon components of each port survive. In the order $S,E$ the normalised projection is $\ket x_R(a\ket{00}+b\ket{01})+\ket y_R\ket{10}$ with $|a|^2+|b|^2=1$ and $\|x\|^2+\|y\|^2=1$, where $a$ and $b$ are the normalised low-level amplitudes of the port. Every pair of reference vectors $\ket x,\ket y$ is reached when $a\ne0$, which is where the maximum lies. After the splitter, contraction with the Bell vector on the reference and the retained output leaves the amplitudes $Mv$ for discarded photon numbers $0$ and $1$, with $v=(x_0,y_0,x_1,y_1)$ and
\begin{equation}
M=\frac1{\sqrt2}\begin{pmatrix}a&0&b\sqrt{1-u}&\sqrt u\\ b\sqrt u&-\sqrt{1-u}&0&0\end{pmatrix}.
\end{equation}
The largest fidelity is $\lambda_{\max}(MM^\dagger)=\tfrac12[1+\sqrt{uz(1-(1-u)z)}]$ with $z=|a|^2$. Maximising over $z\in[0,1]$ gives $z=1/[2(1-u)]$ for $u\le1/2$ and $z=1$ otherwise, which is Eq.~\eqref{eq:projected}. The retained output lies in the qubit code, so an allowed correction enters the Bell overlap through its compression $K$ to the code, with $\|K\|\le1$. Moving $K$ to the reference replaces $\ket x,\ket y$ by $K^T\ket x,K^T\ket y$, which keeps the form of the state and does not increase its norm, so no correction raises the optimum.
\end{proof}

A numerical maximisation over projected product inputs agrees with Eq.~\eqref{eq:projected} to $10^{-9}$ at eight values of $u$. For a leakage probability $p$, the physical input is within trace distance $\sqrt p$ of its normalised projection, on which the physical read is within $\epsilon_{\rm sec}$ of the ideal one, so the Bell fidelity is at most $C_\Pi(u)+\sqrt p+\epsilon_{\rm sec}$. The concave majorant of $C_\Pi$ is $C_\Pi(u)$ for $u\le0.1$ and the line $(29+25u)/54$ above, which is tangent to $C_\Pi$ at $u=0.1$ and reaches $1$ at $u=1$. By Jensen's inequality the majorant bounds the average over branches when only the mean transmissivity is known.

\emph{Drum.} We use the reported average transfer fidelity and its confidence interval~\cite{Reed2017}; the separately fitted storage time of $137~\mu$s is not paired with that fidelity.

\emph{Reset models.} The spectator is a single qubit, and a reset that removes a fraction $P$ of its population acts as amplitude damping with survival $u=1-P$. For the hidden key, the Pauli-encrypted single-rail copy in the spectator is damped and then decrypted; averaging over the key gives $F_e=(1+\sqrt u)^2/4$. For the reverse key, a one-bit $\{I,Z\}$ key is stored as $\ket t$ in the spectator; decay of $\ket1$ yields the wrong correction, so $F_e=(1+u)/2=1-P/2$. The device of Example~\ref{ex:assist} gives $(1+\sqrt u)/2$. Only the storing device loses $1\%$ of its target population in the reset; the hidden-key, reverse-key and assistance models have no target loss.

\end{document}